# Inverse design of two-dimensional multi-level beam-switching metasurfaces under global thermo-optic control

Chanhyung Park[1,2], Jaehyun Jeon[1] and Min Seok Jang[1,*]

[1]School of Electrical Engineering, Korea Advanced Institute of Science and Technology (KAIST), Daejeon, 34141, Republic of Korea

[2]KAIST InnoCORE PICORE Center (Photonic artificial Intelligence COmputing REsearch Center), Korea Advanced Institute of Science and Technology (KAIST), Daejeon, 34141, Republic of Korea

[*]Email: jang.minseok@kaist.ac.kr

**Abstract:** Active beam-steering metasurfaces offer compact and reconfigurable wavefront control for applications such as LiDAR and free-space optical communication, but they require many independently addressed electrodes. Inverse design has enabled beam switching between discrete diffraction orders using a single global gate voltage, which simplifies driving and approaches beam steering as the number of states grows. However, these are one-dimensional gratings with only a few states, whereas a two-dimensional field of view requires many. Two-dimensional, multi-level thermo-optic beam switches are numerically designed using a reflective germanium metasurface controlled only by temperature. At 6.5 µm, multi-temperature inverse design yields 4-, 8-, 12- and 16-level switches operating between 300 and 500 K, with a refractive-index change of only 0.093. Heating shifts the spectrum almost rigidly, confining all states to a 2.2% wavelength band. The advantage of freeform over discrete-rectangle geometries grows with the number of states. The freeform designs achieve mean relative efficiencies of 0.99, 0.79 and 0.54 for 4, 8 and 12 levels and keep the target order dominant at all 16 levels. The rectangle design does so at only 11. Finally, tolerance to fabrication errors is improved by incorporating eroded and dilated geometries into the optimization.

# Introduction

Active beam steering, in which the direction of a light beam is changed on demand, is a key function for applications such as light detection and ranging (LiDAR) and free-space optical communication[1, 2]. Metasurfaces provide a compact and versatile platform for shaping optical wavefronts by tailoring the amplitude, phase and polarization of light through engineered subwavelength structures[3-6]. Active metasurfaces offer on-demand control of optical wavefronts, allowing a single device to reconfigure its optical response during operation[6-11]. In a beam-steering metasurface, many independent electrodes set the local phase to impose a phase gradient across the aperture, so that the deflection angle can be varied continuously[12, 13]. Many applications require a two-dimensional field of view, so the beam has to be steered in two dimensions rather than along a single axis.

This continuous control comes at the cost of complex driving. Various tuning mechanisms have been employed for beam steering and switching, including liquid crystals[14, 15], phase-change materials[16, 17], electrostatic carrier-density modulation[18-20] and mechanical actuation[21, 22]. In electro-optic metasurfaces, the wavefront is usually shaped by gate electrodes that address the meta-atoms individually or in small groups. Such a method requires complex driving circuits[12, 13], and grouping the meta-atoms samples the phase profile coarsely, which lowers the efficiency at large deflection angles[23]. Previous studies have shown that each element can be wired individually in one dimension, where stripe electrodes can be fanned out along one edge of the array[12, 13, 24]. In a two-dimensional array, however, the number of control lines grows with the area of the array rather than its width, and the inner elements cannot be reached from an edge. The lines therefore have to be routed between closely spaced elements or through an active-matrix backplane beneath them[24-26]. Row–column addressing reduces the number of lines, but it still applies a different signal at each position[26]. Because of this wiring burden, most electrically tunable beam-steering metasurfaces are one-dimensional, and two-dimensional pixel-addressed metasurfaces have so far been demonstrated only with small arrays, such as a $10 \times 10$ pixel array in which every pixel is wired individually[24].

Single-gate beam switching has been proposed to remove this wiring: instead of steering the beam continuously, it switches the beam among a discrete set of diffraction orders[18]. This approach controls the whole metasurface with one gate voltage and relies on a pattern designed so that different voltages send the light into different diffraction orders[18, 19]. The driving becomes far simpler, but the function is limited to the few directions that the device can address. Using graphene as the tunable layer, recent studies have achieved two-state switching in experiment[18] and up to four-state switching in simulation[19]. These devices are one-dimensional gratings that deflect the beam along a single axis. As the number of addressable states grows, beam switching approaches beam steering, while the driving remains a single global control. A two-dimensional pattern needs no additional wiring, but it needs many more states, because the number of directions grows as the square of the number along each axis. Graphene, however, is only a single atomic layer thick, so the optical response can change only within a narrow range, which limits the number of switching states.

Thermo-optic tuning also controls the whole device with a single parameter, and its tuning range can be enlarged by using a thick tunable layer. The temperature dependence of the refractive index of semiconductors such as silicon and germanium[27, 28] allows continuous and reversible tuning, as demonstrated in thermally reconfigurable metalenses[29] and semiconductor metasurface resonators[30]. Because the thermo-optic index change is small, such metasurfaces often exploit high-Q resonances, where a temperature-induced shift of the resonance frequency can produce substantial changes in the amplitude and phase of the transmitted and reflected light[30-34]. For example, resonant silicon metasurfaces have been used for one-dimensional thermo-optic beam switching, but each element is heated separately[31, 32]. Alternatively, the thermo-optic phase change can be increased by using a thicker tunable layer, because it scales with the product of the index change and the layer thickness. Unlike monolayer graphene, a thermo-optic layer can be several micrometers thick. Resonances in the layer can further enhance the effect of the index change.

Making one fixed pattern send the light into a different diffraction order at each of many closely spaced temperatures is a demanding design problem, because the index change between neighboring temperatures becomes small while the number of competing orders grows. A 12-level device has to suppress 12 other propagating orders at each temperature, whereas the one-dimensional single-gate gratings have only a few[18, 19]. Conventional active beam-switching designs have often relied on predefined resonator geometries with prescribed phase profiles[14, 21, 32]. Such fixed-form designs explore only a small part of the possible design space[35]. Inverse design instead optimizes metasurface geometries with many degrees of freedom across multiple operating conditions simultaneously[36-39]. In freeform design, both the shape and the topology of the pattern can change, while filtering and projection of the pattern keep it fabricable[35, 40, 41]. Recent studies have demonstrated inverse-designed active beam-switching metasurfaces using gradient-based optimization and genetic algorithms to achieve high directional selectivity and diffraction efficiencies[18, 19, 42]. However, these demonstrations have primarily been limited to one-dimensional beam deflection and a small number of operating states. For two-state switching in a one-dimensional grating, freeform designs come closer to the theoretical bound than more constrained ones[43]. It remains unclear, however, how the need for geometric freedom changes as the number of states grows.

In this study, we numerically design two-dimensional, multi-level thermo-optic beam switches with a reflective germanium metasurface, which consists of a 500-nm patterned Ge layer, a 3.5-μm unpatterned Ge layer and an Au back-reflector. Because the whole metasurface is tuned through its temperature, no electrode array or per-element wiring is needed, and the pattern alone determines where the beam goes at each temperature. We develop an inverse-design framework based on automatic differentiation[44, 45] that maximizes the relative efficiency at all operating temperatures, with the largest weight on the weakest channels, and apply it to two design spaces with different geometric freedom, discrete rectangles and freeform designs. At a wavelength of 6.5 µm, a single pattern switches the reflected beam among 4, 8 and 12 diffraction orders as the temperature is raised from 300 to 500 K, with the target order the brightest at every design temperature. For four levels, both design spaces reach a mean relative efficiency close to unity, whereas for 8 and 12 levels the freeform designs perform clearly better, and only a freeform design still switches the beam at 16 levels. We further compare the designs with an upper bound on the efficiency and use a quasinormal mode analysis to explain how a small index change switches the beam and what limits the number of states. We also evaluate the tolerance of the designs to fabrication errors and show that including eroded and dilated patterns in the optimization makes them more robust.

# Results

## Thermally addressed beam switching with a germanium metasurface

The metasurface operates in reflection at a free-space wavelength of $\lambda = 6.5$ µm (Fig. 1b). It consists of a 500-nm-thick patterned Ge layer on a 3.5-µm-thick unpatterned Ge layer, a 10-nm Ti adhesion layer and an optically thick Au back-reflector, and is illuminated at normal incidence. The unpatterned Ge layer does not change how far the spectrum shifts with temperature, which is set by $\Delta n/n$, but it lengthens the round trip of light between the pattern and the back-reflector, which allows resonances narrower than the shift between neighboring design temperatures despite the absorption in the metal. The refractive index of Ge at 6.5 µm increases from 4.011 at 300 K to 4.104 at 500 K ($\Delta n = 0.093$)[27]. This wavelength is close to those of the single-gate graphene switches[18, 19], which allows a comparison. Because Ge is transparent across the mid-infrared and its refractive index and thermo-optic coefficient change little with wavelength, the designs can be transferred to other wavelengths, such as the atmospheric windows, by scaling the dimensions and re-optimizing the pattern.

We divide the range from 300 to 500 K into $N$ equally spaced temperatures $T_1, \ldots, T_N$ and assign a different target diffraction order to each of them (Fig. 1a). We consider $N = 4$, 8 and 12. As $N$ increases, the index difference between adjacent temperatures shrinks, to only $\Delta n \approx 0.008$ for $N = 12$, and the design becomes increasingly difficult.

The target orders are arranged around the zeroth order, and as the temperature increases the target order moves clockwise in $k$-space (Fig. 1a). For $N = 4$, the targets are the four first orders, $(0, 1) \rightarrow (1, 0) \rightarrow (0, -1) \rightarrow (-1, 0)$. For $N = 8$, the four diagonal orders $(\pm 1, \pm 1)$ are added, so that the target moves through all eight orders with $|m| \leq 1$ and $|n| \leq 1$, starting from $(0, 1)$. For $N = 12$, the targets are the 12 orders with $|m| + |n| \leq 2$, and the target order also rotates clockwise.

The period $\Lambda$ determines which orders can propagate, since order $(m, n)$ leaves the surface at $\sin \theta_{mn} = (\lambda/\Lambda)(m^2 + n^2)^{1/2}$. We chose $\Lambda = 9$, 12 and 14 µm so that all target orders propagate while the nearest higher orders, $(\pm1, \pm1)$ for $N = 4$, $(\pm2, 0)$ and $(0, \pm2)$ for $N = 8$, and $(\pm2, \pm1)$ and $(\pm1, \pm2)$ for $N = 12$, are evanescent ($(\lambda/\Lambda)(m^2 + n^2)^{1/2} = 1.02$, 1.08 and 1.04). No reflected power is therefore lost to higher orders. At each temperature, the pattern has to suppress $N$ other propagating orders ($N - 1$ other targets and the specular reflection), whereas the one-dimensional single-gate gratings have only a few propagating orders[18, 19]. The target orders leave the surface at polar angles of 46° ($N = 4$), 33–50° ($N = 8$) and 28–68° ($N = 12$).

To examine how geometric design freedom affects this multi-state operation, we optimize two classes of patterns for each $N$: discrete rectangles and freeform designs (Fig. 1c). Both are designed for the same temperature-to-diffraction-order assignments, allowing their switching performance to be compared under the same operating conditions.

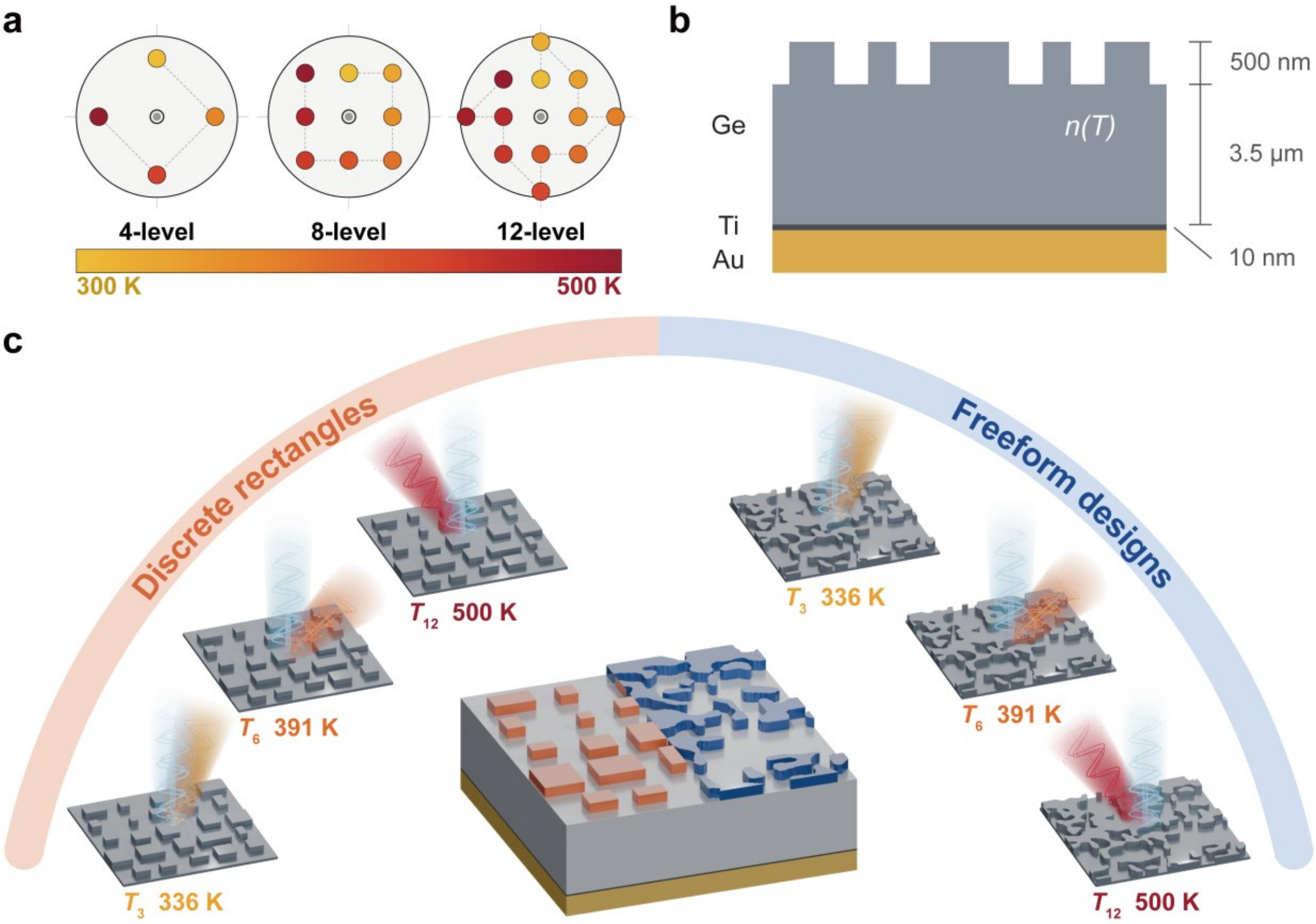

**Figure 1 | Two-dimensional multi-level beam switching with a thermo-optic germanium metasurface.** **a**. Target diffraction orders in $k$-space for 4-, 8- and 12-level switching. The circle marks the light cone ($|k_{\parallel}| = k_0$), and the dot color gives the temperature (300–500 K, color bar) at which each order is addressed. Dashed lines connect consecutive temperatures. For each $N$, all target orders propagate and all higher orders are evanescent. **b**. Cross-section of the reflective metasurface: a 500-nm patterned Ge layer on a 3.5-μm unpatterned Ge layer, a 10-nm Ti adhesion layer and an Au back-reflector. The Ge refractive index $n(T)$ is temperature dependent. **c**. The two design spaces, discrete rectangles (left arc) and freeform designs (right arc), illustrated for the 12-level device at $T_3 = 336$ K, $T_6 = 391$ K and $T_{12} = 500$ K. Normally incident light (blue) is reflected into a different direction at each temperature. Center: a unit cell that combines both design spaces, for illustration.

## Multi-temperature inverse design

For each temperature $T_i$, we quantify how well the reflected light is routed by the relative efficiency $\eta_i$, the fraction of the reflected power that goes into the target order:

$$\eta_i = \frac{R_i^{\text{tgt}}}{\sum_{(m,n)} R_i^{(m,n)}} \tag{1}$$

Here $R_i^{(m,n)}$ is the diffraction efficiency of order $(m, n)$ at $T_i$, $R_i^{\text{tgt}}$ is the diffraction efficiency of the target order at $T_i$, and the sum runs over all propagating orders. To enforce high relative efficiency across all $N$ temperatures, we evaluate the beam-switching performance by the lowest relative efficiency. For gradient-based optimization, the minimum is replaced by a smooth approximation $F$, the softmax-weighted mean

$$F = \sum_{i=1}^{N} w_i \eta_i \,, \;\; w_i = \frac{\exp(-\beta \eta_i)}{\sum_{j=1}^{N} \exp(-\beta \eta_j)} \tag{2}$$

with $\beta = 3$. A strict minimum would update the design only through the weakest channel, and the mean could leave one channel far below the others. With $\beta = 3$, the weakest channels receive the largest weights, but every channel still contributes to the gradient.

Both design spaces are optimized within the same gradient-based framework (Fig. 2). To account for fabrication constraints, we define the loss function as $L = -F + P$, where $P$ is a fabrication penalty. The latent variables ($\theta$) and fabrication penalty ($P$) are defined separately for each design space. At each iteration, the latent variables are mapped to a Ge pattern, whose optical response is evaluated at all $N$ temperatures in parallel using rigorous coupled-wave analysis (RCWA)[46]. The gradient of the loss with respect to $\theta$ is obtained by automatic differentiation through the simulations. The latent variables $\theta$ are updated with the Adam optimizer for 800–1,000 iterations. Supplementary Note 1 shows how the pattern and the relative efficiency at each temperature evolve during the optimization of the 4-level designs. Each configuration is optimized several times with different random initializations and optimization settings, and the best binary design is kept. The 12-level freeform design of Fig. 4c was obtained by fine-tuning a design from the robust optimization described below. The spread over initializations is given for the 12-level freeform designs in Supplementary Note 2.

**Discrete rectangles.** The unit cell is divided into a $5 \times 5$ grid of square cells, each with a side length of $d = \Lambda/5$ (1.8, 2.4 and 2.8 µm for $N = 4$, 8 and 12, respectively). Each cell contains one Ge rectangle with edges parallel to the $x$ and $y$ axes. Four components of the latent variables $\theta_{\text{rect}}$ specify the distances from the cell center to the four edges of the rectangle, determining both its size and position (Supplementary Note 3 and Supplementary Fig. 3). Thus, the 25 rectangles are parameterized by 100 latent variables. We introduce a length-scale penalty $P_{\text{rect}}$ that uses squared rectified linear unit (ReLU) functions to ensure minimum feature widths ($w$) and separations ($g$). Here, $w$ denotes the width of each rectangle in both lateral directions, and $g$ denotes the edge-to-edge gap between adjacent rectangles.

The penalty is applied when $w$ falls below the minimum width ($w_{\min}$) or $g$ falls below the minimum gap ($g_{\min}$), with each contribution proportional to the squared shortfall. Both thresholds are set to $w_{\min} = g_{\min} = d/4$ (450, 600 and 700 nm for $N = 4$, 8 and 12, respectively).

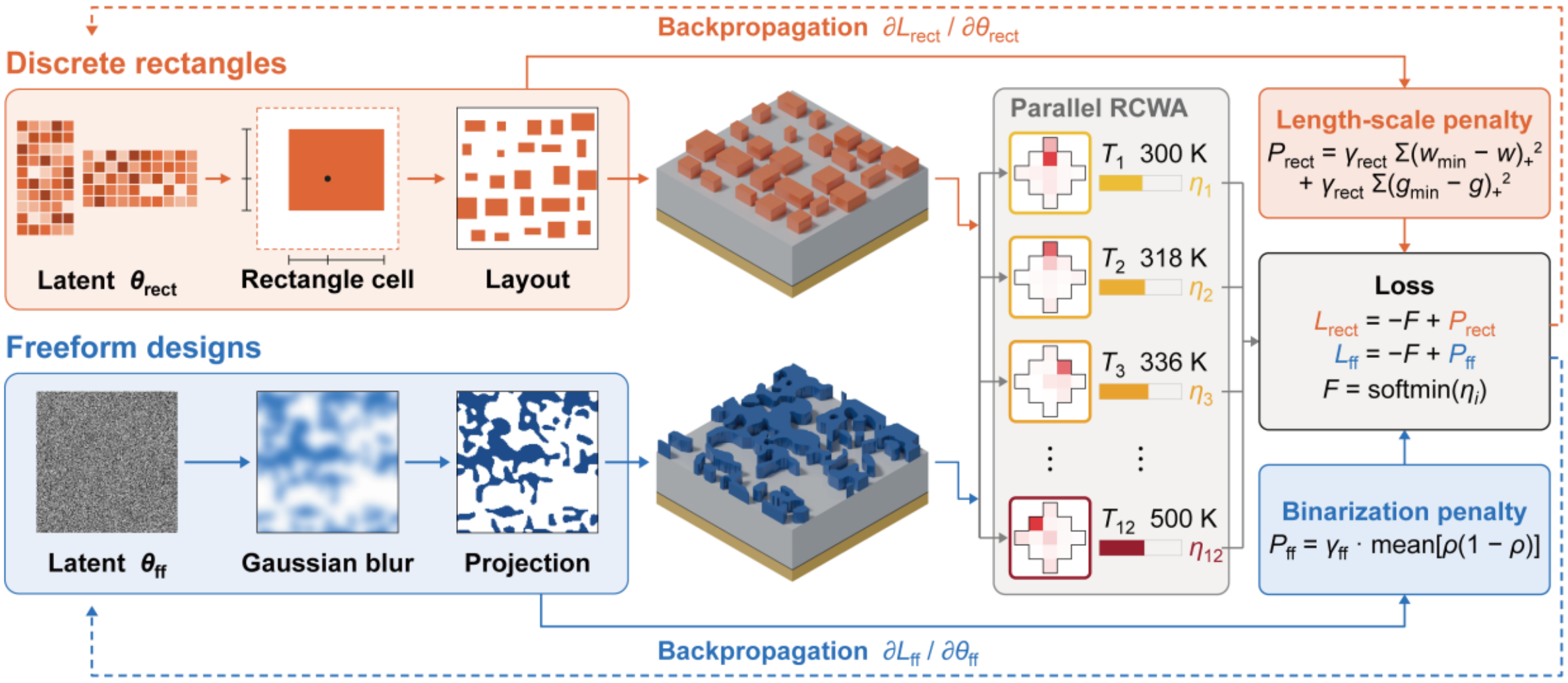

**Figure 2 | Multi-temperature inverse-design framework.** The same framework is used for two design spaces, discrete rectangles (orange) and freeform designs (navy). For discrete rectangles, the latent variables $\theta_{rect}$ (four per cell) set the distances from each cell center to the four edges of one rectangle, which fixes its position and side lengths, and the 5 × 5 cells form the layout. For freeform designs, the latent pixel map $\theta_{ff}$ (100-nm pixels) is passed through a sigmoid, a Gaussian filter whose width increases during optimization and a projection whose steepness increases during optimization. The resulting structure is simulated at all temperatures $T_1 \ldots T_N$ in parallel by RCWA. Insets show the reflected diffraction-efficiency maps and the relative efficiency $\eta_i$ (Eq. 1) of the 12-level freeform design. The $\eta_i$ are combined into $F = \mathrm{softmin}(\eta_i)$ (Eq. 2). A length-scale penalty $P_{rect}$ (rectangles) or a binarization penalty $P_{ff} = \gamma_{ff} \cdot \mathrm{mean}[\rho(1 - \rho)]$ (freeform) is added to $-F$, and the gradients of the losses $L_{rect}$ and $L_{ff}$ are back-propagated to the latent variables (dashed arrows).

**Freeform designs.** The freeform pattern is defined on a grid of 100 nm × 100 nm pixels: 90 × 90, 120 × 120 and 140 × 140 pixels for $\Lambda = 9$, 12 and 14 µm, respectively. To suppress features that are too small to fabricate, the pattern is generated from a latent pixel map $\theta_{ff}$ through three steps (Fig. 2 and Supplementary Note 3). First, $\theta_{ff}$ is passed through a sigmoid function to constrain the pixel values between 0 and 1. Second, Gaussian filtering with periodic boundary conditions smooths the pixel distribution and suppresses small features. The filter width $\sigma$ is gradually increased from 0.01 to 3 pixels (3.5 pixels for $N = 12$) over the first 40% of the iterations, allowing greater geometric freedom in the early stages of optimization while progressively smoothing the pattern. Third, a projection step drives the pixel values toward 0 (air) or 1 (Ge), with the projection steepness $\kappa$ increased from 5 to 400 during optimization. After the first 40% of the iterations, a binarization penalty $P_{ff}$ is introduced, calculated as $\gamma_{ff}$ times the mean of $\rho\,(1 - \rho)$ over all pixels, where $\rho$ denotes the projected pixel density and $\gamma_{ff}$ controls the penalty strength. This penalty suppresses intermediate pixel values, promoting a binary Ge–air pattern. The final design is fully binarized.

The optimization uses Fourier truncation orders of [15, 15] ($31 \times 31 = 961$ harmonics). Every final binary design is then evaluated and reported with orders of [25, 25] ($51 \times 51 = 2,601$ harmonics). The 8-, 12- and 16-level freeform designs were further fine-tuned with orders of [25, 25].

## Multi-level beam-switching performance

The discrete-rectangle designs keep the target order brightest at every temperature for $N = 4$, 8 and 12, but their mean relative efficiency falls from 0.97 to 0.36 as $N$ increases (Fig. 3). For $N = 4$, the device directs the reflected light into the four first orders with a mean relative efficiency of 0.97. For $N = 8$ and 12, the mean relative efficiency is 0.55 and 0.36, respectively (Fig. 3b,c). The mean diffraction efficiency into the target order is 0.27, 0.12 and 0.11 for $N = 4$, 8 and 12. The diffraction-efficiency maps at all temperatures are given in Supplementary Note 4.

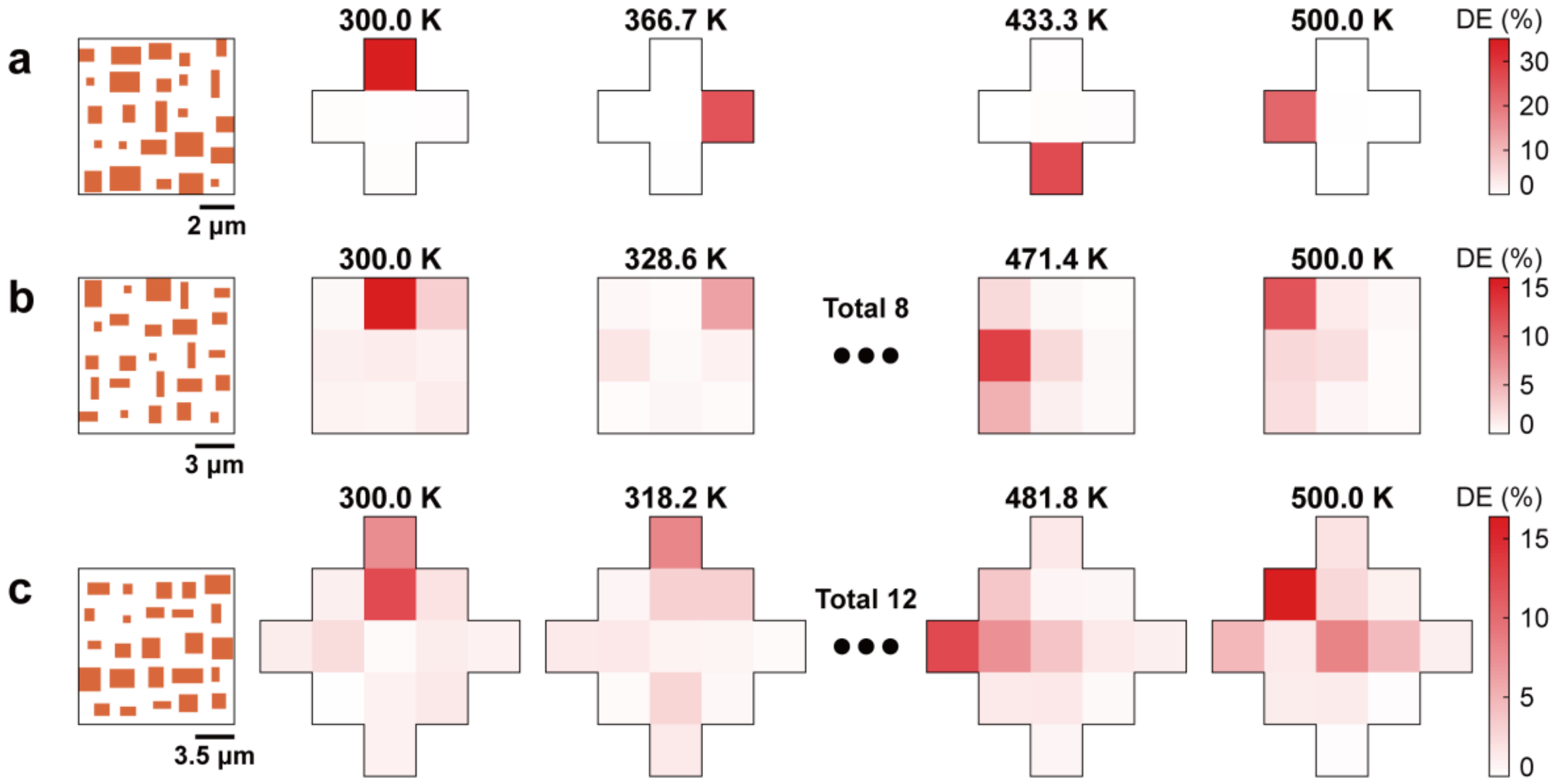

**Figure 3 | Discrete-rectangle designs for 4-, 8- and 12-level switching. a–c**. Unit cell of the optimized 4-level (**a**, period 9 μm), 8-level (**b**, 12 μm) and 12-level (**c**, 14 μm) designs (left, patterned Ge in orange) and reflected diffraction efficiency (DE) of the propagating diffraction orders ($|m| + |n| \leq 1$ for 4-level, $3 \times 3$ for 8-level and $|m| + |n| \leq 2$ for 12-level) at four representative temperatures. Color scales are set separately for each row.

The freeform designs also keep the target order brightest at every temperature and reach a higher mean relative efficiency than the rectangles for every $N$. The mean relative efficiency is 0.99, 0.79 and 0.54 for $N = 4$, 8 and 12 (Fig. 4 and Supplementary Fig. 4). The mean diffraction efficiency into the target order is 0.35, 0.16 and 0.18.

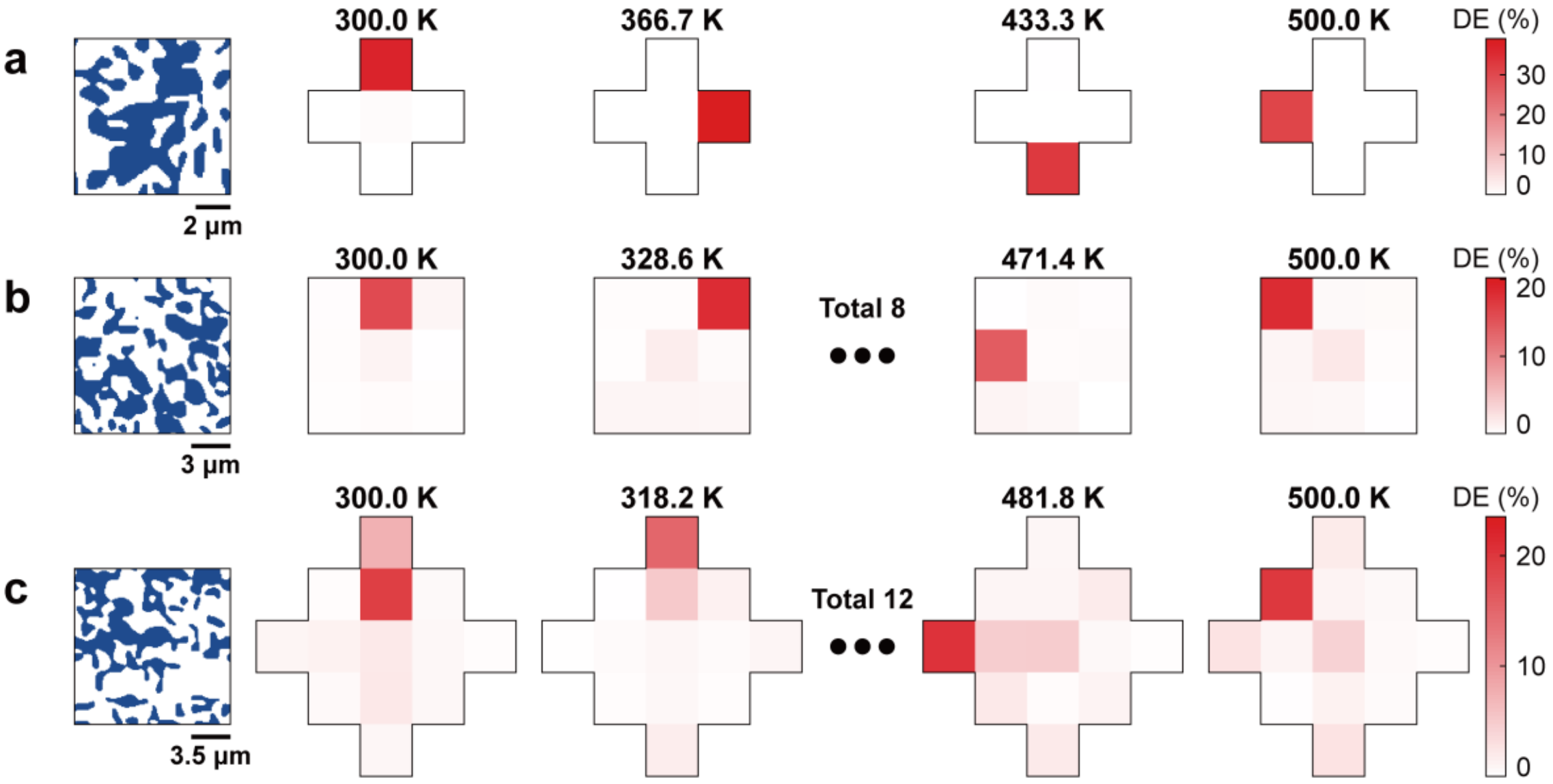

**Figure 4 | Freeform designs for 4-, 8- and 12-level switching. a–c**. Unit cell of the optimized 4-level (**a**, period 9 µm), 8-level (**b**, 12 µm) and 12-level (**c**, 14 µm) freeform designs (left, patterned Ge in navy) and reflected diffraction efficiency (DE) of the propagating diffraction orders ($|m| + |n| \leq 1$ for 4-level, $3 \times 3$ for 8-level and $|m| + |n| \leq 2$ for 12-level) at four representative temperatures. Color scales are set separately for each row.

In both design spaces, the diffraction efficiency is well below the relative efficiency because the Ti and Au layers absorb part of the light, mostly in the Au back-reflector (85–88% of the absorbed power, Supplementary Table 1). At the design temperatures, the total reflection is between 0.11 and 0.45, depending on the design and the temperature (Supplementary Note 5). Freeform designs optimized for the diffraction efficiency itself reflect 0.57–0.74 of the incident power and reach a mean diffraction efficiency of 0.64, 0.32 and 0.22, while the mean relative efficiency falls to 0.89, 0.52 and 0.36 (Table 1 and Supplementary Note 6).

Overall, the advantage of the freeform design space grows with the number of levels (Table 1). For $N = 4$, both reach a mean relative efficiency close to unity (0.97 for rectangles and 0.99 for freeform). For $N = 8$ and 12, the freeform designs reach 0.79 and 0.54, compared with 0.55 and 0.36 for rectangles, and their diffraction efficiency is also higher. The difference becomes decisive for $N = 16$ (period 16 µm, Supplementary Note 7). The freeform design still switches the beam, with the target order the brightest order at all 16 temperatures and a mean relative efficiency of 0.31. The rectangle design fails at 5 of the 16 temperatures, where a non-target order is brighter, and its mean relative efficiency drops to 0.18. When the diffraction efficiency itself is optimized, the freeform designs are ahead already for four levels (Table 1). Independent finite-element simulations confirm that the target order remains the brightest reflected order at every design temperature for all six main designs and the 16-level freeform design, yielding mean relative efficiencies within 0.02 of RCWA for rectangles (0.95, 0.53, 0.35 and 0.17) and 0.05–0.10 lower for freeform designs (0.92, 0.69, 0.48 and 0.26), with the freeform advantage preserved for $N \geq 8$ (Supplementary Note 8).

The switching behavior persists between the design temperatures and does not depend on how the target orders are ordered. Sweeping the temperature from 300 to 500 K in steps of 2 K (Supplementary Note 5) shows that the diffraction efficiency into each target order forms a clear peak near its design temperature. For the 12-level freeform design, assigning the target orders row by row or along the diagonals, instead of clockwise, gives a similar mean relative efficiency (Supplementary Note 2).

**Table 1 | Performance of the selected designs.** Relative efficiency, $\eta_i$ (Eq. 1). Diffraction efficiency, absolute diffraction efficiency into the target order. Values are averages over the $N$ operating temperatures, with the lowest value in parentheses. Absolute-efficiency designs are optimized for the worst-channel diffraction efficiency instead of the relative efficiency (Supplementary Note 6). For $N = 16$ (Supplementary Note 7), the target order of the rectangle design is not the brightest order at 5 of the 16 temperatures.

| $N$ | Period (μm) | Relative efficiency | | Diffraction efficiency | |
| --- | --- | --- | --- | --- | --- |
| | | **Discrete rectangles** | **Freeform designs** | **Discrete rectangles** | **Freeform designs** |
| Relative-efficiency designs | | | | | |
| 4 | 9 | 0.97 (0.95) | 0.99 (0.98) | 0.27 (0.23) | 0.35 (0.31) |
| 8 | 12 | 0.55 (0.49) | 0.79 (0.72) | 0.12 (0.06) | 0.16 (0.13) |
| 12 | 14 | 0.36 (0.30) | 0.54 (0.50) | 0.11 (0.08) | 0.18 (0.14) |
| 16 | 16 | 0.18 (0.11) | 0.31 (0.25) | 0.07 (0.04) | 0.15 (0.12) |
| Absolute-efficiency designs | | | | | |
| 4 | 9 | 0.69 (0.61) | 0.89 (0.87) | 0.46 (0.43) | 0.64 (0.61) |
| 8 | 12 | 0.39 (0.33) | 0.52 (0.48) | 0.22 (0.19) | 0.32 (0.29) |
| 12 | 14 | 0.25 (0.15) | 0.36 (0.30) | 0.13 (0.07) | 0.22 (0.18) |

## Efficiency bound and switching mechanism

The efficiencies fall as $N$ increases, and the optimization alone cannot tell whether this reflects a physical limit or a shortcoming of the designs. We therefore calculated an upper bound on the worst-channel diffraction efficiency by writing the scattering problem at all $N$ temperatures as a quadratically constrained quadratic program (QCQP) and relaxing it to a semidefinite program (SDP)[43,47]. The QCQP contains constraints that require the same pattern at every temperature. It cannot be solved exactly, but the SDP gives a value that no pattern on the 100-nm design grid can exceed. This approach has been applied to two-state problems, including switching between two diffraction orders of a one-dimensional liquid-crystal grating[43]. Here we apply it to up to 12 states of a two-dimensional pattern.

Compared with this bound, the absolute-efficiency freeform designs (Supplementary Note 6) come reasonably close to the limit for $N = 4$, but fall progressively further below it for $N = 8$ and 12 (Fig. 5a). Their worst-channel diffraction efficiencies are 0.61, 0.29 and 0.18, corresponding to 74, 39 and 23% of the bound (0.83, 0.75 and 0.77). The bound also falls when the temperatures are brought closer together, to 0.38, 0.42 and 0.44 at a spacing of 3 K (Fig. 5a). The index difference between neighboring states therefore limits the efficiency. For 8 and 12 levels, however, the gap is too large to tell whether the lower efficiencies are fundamental. The reason lies in the relaxation. In multi-level switching, the QCQP includes constraints for every pair of different temperatures. Before the relaxation, the fields at all temperatures form a single solution, so these constraints together ensure that they come from the same pattern. After the relaxation, each constraint only needs to hold in expectation, which no longer guarantees a common pattern. As a result, the bound depends on the spacing of the temperatures, but adding states does not lower it systematically (Fig. 5a). It captures how far two neighboring states can be separated, but not how many states can be packed into the tuning range. More detailed results and analysis of the bound are given in Supplementary Note 9.

To understand how the designs switch the beam, we used quasinormal mode (QNM) analysis. In one-dimensional graphene gratings that switch the beam between two or three diffraction orders with a single gate, this analysis has explained the switching as interference between a few tunable QNMs and a non-resonant background[18, 19]. We applied the same analysis to the absolute-efficiency designs, using the poles of the reflection coefficients at complex frequencies (Supplementary Note 10). Heating shifts all modes together. Between 300 and 500 K, the dominant modes move down in frequency by 2.1–2.4% for $N = 4$, 8 and 12 (Fig. 5b and Supplementary Table 2). This is close to the relative index change of 2.3%, as expected for modes whose fields lie mostly inside the Ge. The spectrum of the device therefore shifts almost rigidly with temperature, by 0.73 nm per kelvin (Fig. 5c), and the same holds for the designs of Figs. 3 and 4 (Supplementary Note 11). In effect, the device sends neighboring wavelengths into different diffraction orders, and heating moves this spectrum across the operating wavelength. All $N$ channels have to fit within a band of about 2.2%, so they are only about 48, 20 and 13 nm apart for $N = 4$, 8 and 12. Resolving them requires spectral features as narrow as this spacing, that is, $\lambda/\Delta\lambda$ of about 140, 320 and 500. As $N$ grows, the channels are packed more closely into the same band, which is consistent with the fall in efficiency.

Unlike the one-dimensional gratings, these narrow spectral features do not arise from a few isolated resonances: the two-dimensional metasurface response involves 35–61 poles at each design temperature. The five dominant modes have quality factors of 25–134, 55–83 and 23–98 for $N = 4$, 8 and 12. For $N = 8$ and 12, they are far too broad to resolve the channels. The narrow features therefore have to come from the background, which contains all the other modes, including 21–46 modes with quality factors above 170 at each temperature (Supplementary Note 10). In most off-target orders, the contribution of the five dominant modes and this background have similar magnitudes and nearly opposite phases, suppressing those orders by destructive interference, as in the one-dimensional gratings. In the 4-level design, the background is as large as the contribution of the dominant modes and varies faster with wavelength (Supplementary Fig. 10). Even for $N = 4$, more than five broad modes contribute substantially to the reflection, and the same modes contribute to all four channels. The switching therefore cannot be assigned to individual modes, as also noted for four-level switching in a one-dimensional grating[19].

The designs of Figs. 3 and 4 work only near the design wavelength (Supplementary Note 12). Their mean relative efficiency stays above half of its maximum over a wavelength range of only 14–24 nm. The reason is the rigid shift of the spectrum. Increasing the wavelength by 0.73 nm has the same effect as cooling by 1 K. For $N = 8$ and 12, the efficiency peaks are 20–34 K wide in temperature (Supplementary Note 5), which corresponds to 14–25 nm in wavelength. The designs also require near-normal incidence, with an angular range of 1.3–3.1°, and $x$-polarized light. For $y$-polarized light, the mean relative efficiency drops to 0.05–0.14.

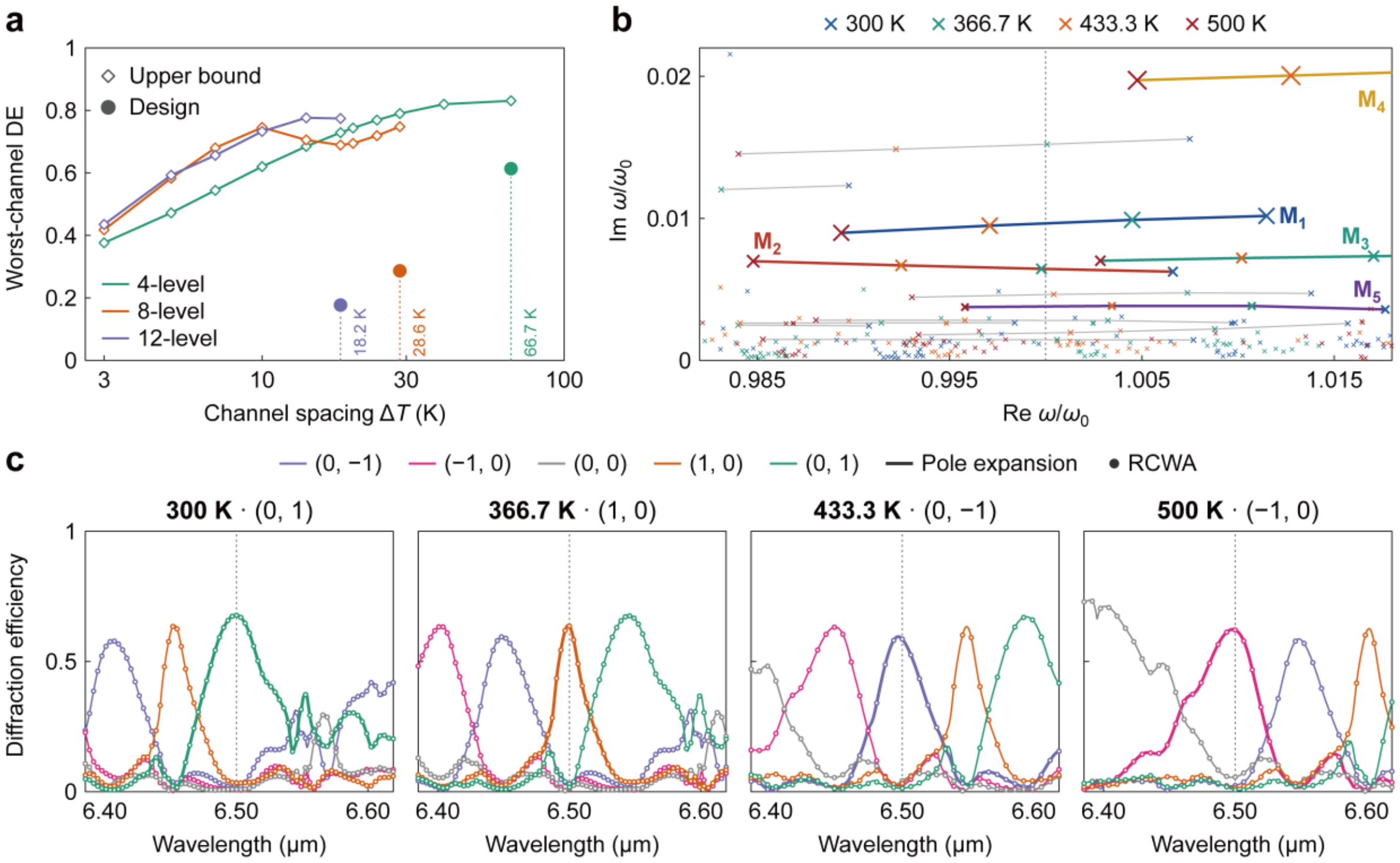

**Figure 5 | Efficiency bound and switching mechanism.** **a**. Upper bound on the worst-channel diffraction efficiency (open diamonds) versus the channel spacing $\Delta T$ for $N = 4$, 8 and 12, compared with the absolute-efficiency designs at their operating spacing (filled circles). **b**. Poles of the 4-level absolute-efficiency design in the complex frequency plane $z = \omega/\omega_0$, with $\omega_0 = 2\pi c/(6.5\ \mu\mathrm{m})$, at the four design temperatures. The five modes that contribute most to the reflection at 6.5 µm are labeled $M_1$–$M_5$ in order of their contribution, and the size of each symbol scales with the residue of the pole. Gray lines follow the other tracked modes, small symbols are the remaining poles, and the dotted line marks the operating frequency (Re $z = 1$). **c**. Diffraction efficiency of the same design versus wavelength at the four design temperatures, calculated from the pole expansion (lines) and with RCWA (symbols). In each panel, the order that is the target at that temperature is drawn as a thick line, and the dotted line marks the operating wavelength of 6.5 µm.

## Tolerance to fabrication errors

To include fabrication errors from lithography and etching, we re-simulated each design with all edges moved inwards (erosion, $\Delta < 0$) or outwards (dilation, $\Delta > 0$) by up to 40 nm (Fig. 6a). For rectangles, every side moves by $\Delta$, so each side length changes by $2\Delta$. For freeform designs, the whole Ge–air boundary is shifted outwards or inwards by $\Delta$, so the pattern is eroded or dilated by the same amount everywhere, regardless of its shape.

Designs with a high relative efficiency are the most sensitive to edge deviations, and the freeform designs most of all. By contrast, the rectangle designs with $N = 8$ and 12 are insensitive to such errors. Within $\Delta = \pm 10$ nm, their mean relative efficiency stays above 92% and 93%, respectively, of the nominal value (Fig. 6b, solid lines). The $N = 4$ rectangle design drops from 0.97 to 0.78, and the freeform designs drop from 0.99 to 0.70 ($N = 4$), from 0.79 to 0.47 ($N = 8$) and from 0.54 to 0.42 ($N = 12$) (Fig. 6b,c, solid lines). To reach a high relative efficiency, the light scattered from different parts of the pattern must interfere constructively in the target order and destructively in the other orders, and small changes in the pattern disturb this interference. The freeform designs are the most sensitive, because their Ge–air boundaries are much longer than those of the rectangles, so the same edge shift changes a larger fraction of the pattern. For $N = 8$, the freeform design even falls below the rectangle design at $\Delta = +10$ nm (0.47 against 0.52).

We therefore also optimized robust designs. In these designs, the eroded ($\Delta = -10$ nm) and dilated ($\Delta = +10$ nm) versions of the pattern are simulated together with the nominal one at every iteration, and the softmin is taken over all three geometries and all temperatures (Fig. 6a). For $N = 4$, the robust designs are clearly flatter in both design spaces (Fig. 6b,c, dashed lines). The lowest value of the mean relative efficiency within $\pm 10$ nm rises from 0.78 to 0.83 for rectangles and from 0.70 to 0.88 for freeform, and the nominal value slightly decreases to 0.88 and 0.96. The rectangle designs with $N = 8$ and 12, which are already insensitive, change little. For the freeform designs with $N = 8$ and 12, the lowest value within $\pm 10$ nm rises from 0.47 and 0.42 to 0.50 and 0.45, while the nominal value decreases to 0.67 and 0.52.

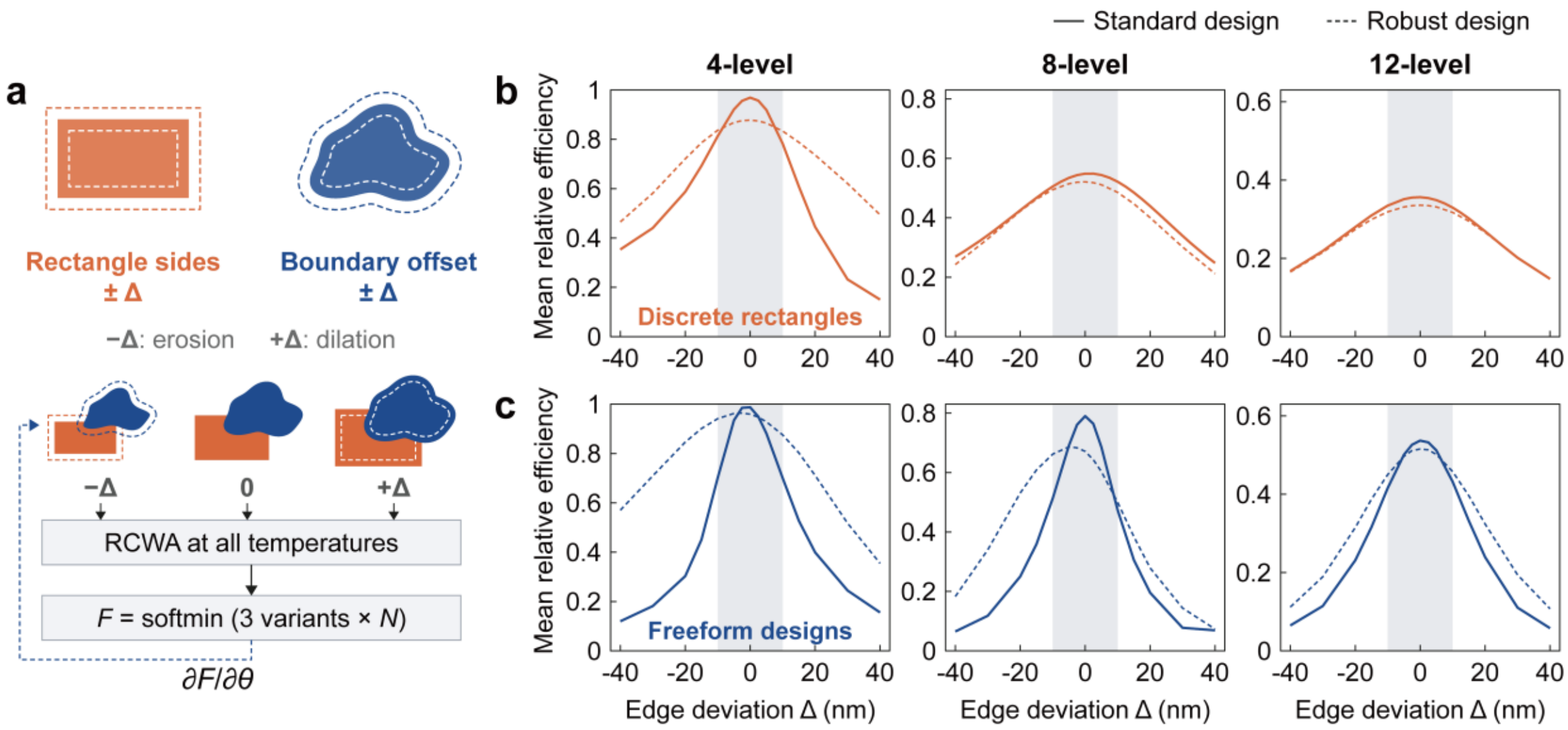

**Figure 6 | Tolerance of the designs to edge deviations. a**. Top: edge-deviation model. Rectangle sides (orange) and freeform boundaries (navy) are moved by $\Delta$, where $-\Delta$ is erosion and $+\Delta$ is dilation. Bottom: robust optimization. The eroded ($-\Delta$), nominal (0) and dilated ($+\Delta$) patterns are simulated at all temperatures, $F$ is the softmin over the three variants and the $N$ temperatures, and its gradient $\partial F/\partial \theta$ is back-propagated. **b,c**. Mean relative efficiency ($\eta_i$ averaged over the $N$ temperatures) versus edge deviation $\Delta$ for the discrete-rectangle (**b**) and freeform (**c**) designs with $N = 4$, 8 and 12. Solid lines, standard designs (Figs. 3 and 4). Dashed lines, robust designs. The shaded band marks $\pm 10$ nm.

## Discussion

Our designs show that a single global parameter can switch a beam among many directions in two dimensions, and that the geometric freedom of the pattern matters more as the number of directions grows. In our simulations, a single Ge metasurface switches a mid-infrared beam between up to 16 directions in two dimensions, with temperature as the only control parameter. Because one parameter controls the whole device, it needs none of the per-element wiring that limits electrically addressed metasurfaces in two dimensions. Multi-temperature inverse design finds patterns in which the target order is the brightest diffraction order at every design temperature, although the refractive index of Ge changes by only 0.093 between 300 and 500 K. For four levels, discrete rectangles and freeform designs reach similar mean relative efficiencies, 0.97 and 0.99. As the number of levels grows, the freeform designs reach higher relative and diffraction efficiencies, and only the freeform design keeps the target order brightest at all 16 temperatures. Including eroded and dilated patterns in the optimization makes the designs more tolerant to edge deviations of $\pm 10$ nm. A quasinormal mode analysis shows that heating shifts all modes together. The spectrum of the device therefore moves almost rigidly with temperature, and an $N$-level switch has to resolve $N$ channels within a band of about 2.2%.

Thermo-optic tuning has some limitations. The whole device has to be heated or cooled to switch the beam, so the switching is much slower than with electro-optic tuning[9, 48]. Repeated heating up to 500 K can cause thermal expansion and stress between the layers, which can affect the long-term durability of the device. Thermal expansion ($5.9 \times 10^{-6}$ $K^{-1}$ for Ge[49], about 5% of the relative thermo-optic coefficient of $1.15 \times 10^{-4}$ $K^{-1}$) and the optical constants of deposited Ge films, which can differ from bulk values, would also shift the operating temperatures. Because a single parameter controls all channels, such shifts can be compensated by recalibrating the channel temperatures. The designs also accept only a narrow range of incidence angles (1.3–3.1°), so the incident beam has to be well collimated, which requires a beam several hundred micrometers wide. For 12 levels, neighboring channels are only 18 K apart, so the temperature has to be controlled and kept uniform across the device to within a few kelvin. In addition, the results presented here are based on simulations and remain to be confirmed experimentally.

As the number of states grows, beam switching with a single global control approaches beam steering. The rigid shift of the spectrum indicates what limits this number. Between the lowest and the highest temperature, the spectrum shifts by a fraction $\Delta n/n$ of the wavelength (2.3% here), and two channels can be separated only if they are at least one feature width $\Delta\lambda$ apart. The number of states is therefore roughly $(\Delta n/n)(\lambda/\Delta\lambda)$. Reaching more states requires a larger relative index change or sharper features. Sharper features, however, absorb more in the metal back-reflector and make the device more sensitive to wavelength and temperature.

The approach itself is not limited to thermo-optic tuning. The design relies only on a change in the optical constants of the structure under a single global control, so the same approach can be combined with faster tuning mechanisms, such as electro-optic gating. More generally, it can be applied to any platform in which a single global parameter changes the optical response of a fixed pattern. Extending the design to transmissive metasurfaces, which many beam-steering systems require, would further broaden the range of applications.

# Methods

## Structure and materials

The layer stack is shown in Fig. 1b. The Au substrate is treated as semi-infinite, and the superstrate is air. The refractive index of Ge at $\lambda = 6.5$ µm is taken from tabulated data at 293, 350, 400, 450 and 500 K[27] (4.0081, 4.0324, 4.0550, 4.0789, 4.1038) and linearly interpolated to the design temperatures $T_i = 300 + (i - 1) \cdot 200/(N - 1)$ K. Absorption in Ge is neglected at this wavelength. The optical constants of Ti and Au are from Palik[50]. At 6.5 µm, $n = 2.22$ and $k = 12.05$ for Ti, and $n = 5.92$ and $k = 38.98$ for Au. Unless stated otherwise, the light is normally incident and polarized along $x$ (the axis of the order index $m$).

### Electromagnetic simulation

Diffraction efficiencies are computed with an RCWA solver[46], and gradients are obtained by automatic differentiation. The Fourier truncation is written as orders $[M_x, M_y]$, meaning that the Fourier harmonics from $-M_x$ to $M_x$ along $x$ and from $-M_y$ to $M_y$ along $y$ are kept, i.e. $(2M_x + 1)(2M_y + 1)$ harmonics. The convergence with the number of Fourier orders is shown in Supplementary Note 13, and a comparison with finite-element simulations (COMSOL Multiphysics) is given in Supplementary Note 8.

### Optimization and selection

Every 25 iterations, the current binary design is evaluated with higher Fourier orders, orders [20, 20] for freeform designs and orders [25, 25] for rectangles, and the design with the highest figure of merit so far is kept. A run stops early when this figure of merit no longer improves. For each configuration, several runs with different random initializations and optimization settings are performed, and the best design is re-simulated with orders [25, 25].

All simulations were run on a workstation with an AMD EPYC 9554 64-core processor and 256 GB of memory.

### Use of generative AI

During the preparation of this work, the authors used Claude (Anthropic) to assist with writing, language editing and code development. The authors reviewed, verified and edited all content and take full responsibility for the publication.

## Data availability

The data that support the findings of this study are available from the corresponding author upon request.

## Code availability

The code used in this study is available from the corresponding author upon request.

## Acknowledgements

This work was supported by the National Research Foundation of Korea (NRF) grant funded by the Korean government (MSIT) (Grant No. RS-2024-00416583, RS-2024-00414119, RS-2026-25621181) and the InnoCORE program of the Ministry of Science and ICT (PICORE Center (Photonic artificial Intelligence COmputing REsearch Center), N10260101).

# Author contributions

C.P. conceived the idea, developed the inverse-design framework and performed the RCWA simulations and optimizations. J.J. performed the finite-element simulations. C.P., J.J. and M.S.J. wrote the manuscript. M.S.J. supervised the project. All authors discussed the results.

# Competing interests

The authors declare no competing interests.

# Supplementary Information

# Inverse design of two-dimensional multi-level beam-switching metasurfaces under global thermo-optic control

Chanhyung Park[1,2], Jaehyun Jeon[1] and Min Seok Jang[1,*]

[1]School of Electrical Engineering, Korea Advanced Institute of Science and Technology (KAIST), Daejeon, 34141, Republic of Korea

[2]KAIST InnoCORE PICORE Center (Photonic artificial Intelligence COmputing REsearch Center), Korea Advanced Institute of Science and Technology (KAIST), Daejeon, 34141, Republic of Korea

[*]Email: jang.minseok@kaist.ac.kr

# Supplementary Note 1 | Optimization trajectories

Supplementary Fig. 1 shows the optimization of the 4-level designs in both design spaces. For the rectangles, $F$ rises quickly during the first 100 iterations and then increases slowly as the rectangle sizes are refined. For the freeform design, the pattern starts from random pixels and forms connected features as the Gaussian filter width $\sigma$ grows. $F$ fluctuates while $\sigma$ increases, and becomes stable once $\sigma$ is fixed and the binarization penalty is switched on, after 40% of the iterations. The final pattern is nearly binary before the last thresholding step.

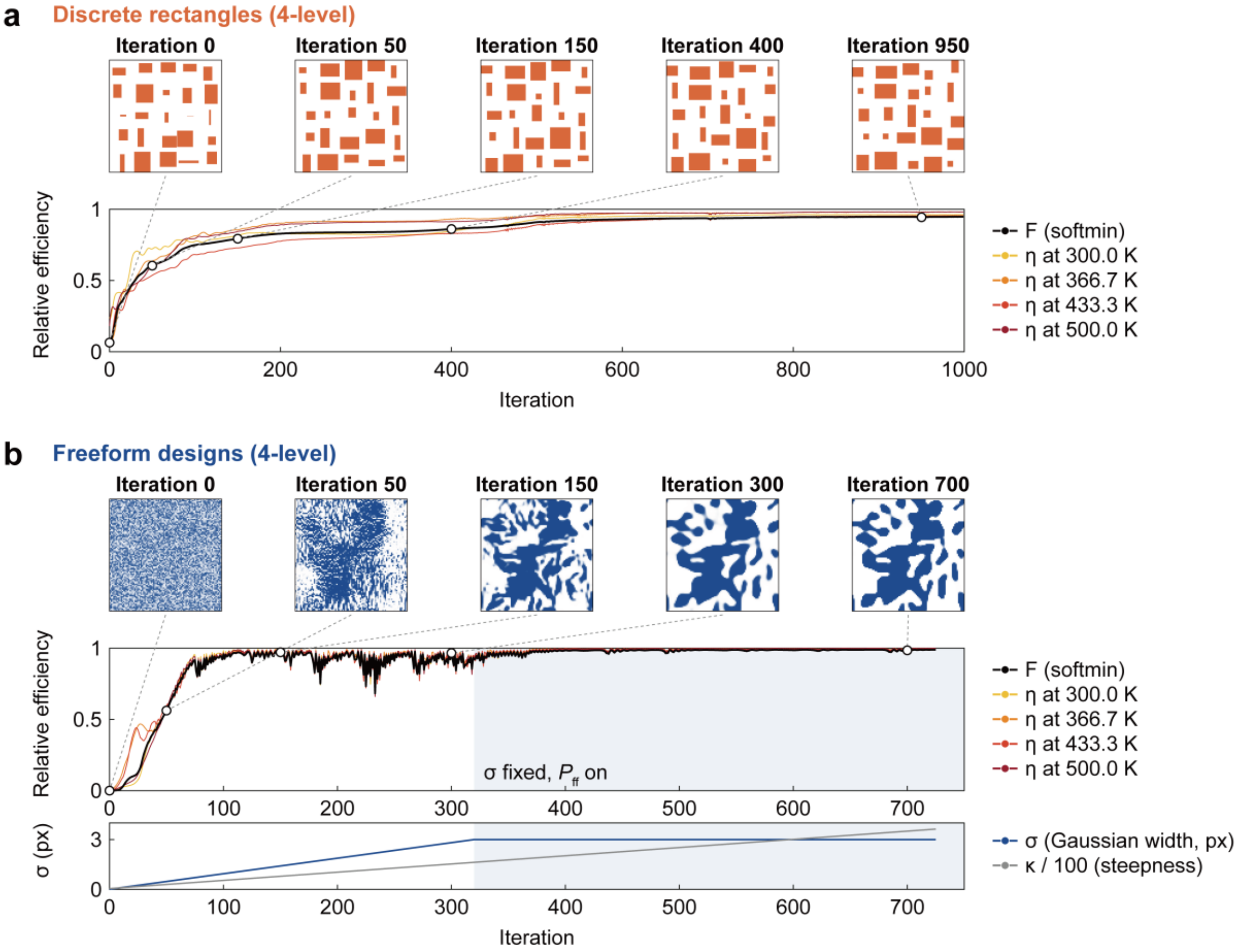

**Supplementary Fig. 1 | Optimization trajectories of the 4-level designs.** **a**. Discrete rectangles. **b**. Freeform design. Top rows, patterns at the marked iterations. Below the patterns, $F$ (black) and the relative efficiency $\eta_i$ at each temperature (colors) versus iteration. Bottom of **b**, Gaussian filter width $\sigma$ and projection steepness $\kappa$ (divided by 100). The shaded region marks the iterations with fixed $\sigma$ and the binarization penalty switched on.

# Supplementary Note 2 | Assignment of target orders to temperatures

In the main text, the target orders are assigned to the temperatures in clockwise order (Fig. 1a). To test whether this choice matters, we optimized 12-level freeform designs with two other assignments (Supplementary Fig. 2a), in which the target order moves through the orders row by row (row order) or along the diagonals (diagonal order). Each was optimized from three random initializations and compared with six designs that use the clockwise assignment.

The mean relative efficiency is $0.45 \pm 0.05$ for the clockwise assignment, $0.46 \pm 0.03$ for the row order and $0.47 \pm 0.04$ for the diagonal order (mean ± standard deviation over the initializations). The best design for each assignment has a mean relative efficiency of 0.51, 0.49 and 0.52 and a lowest relative efficiency of 0.43, 0.41 and 0.44 over the 12 temperatures (Supplementary Fig. 2b). The performance therefore does not depend on the assignment. These values are those of the optimization runs, before the re-simulation described in Methods. The 12-level freeform design of Fig. 4c is not one of these runs: it was obtained by fine-tuning a design from the robust optimization and reaches a mean relative efficiency of 0.54.

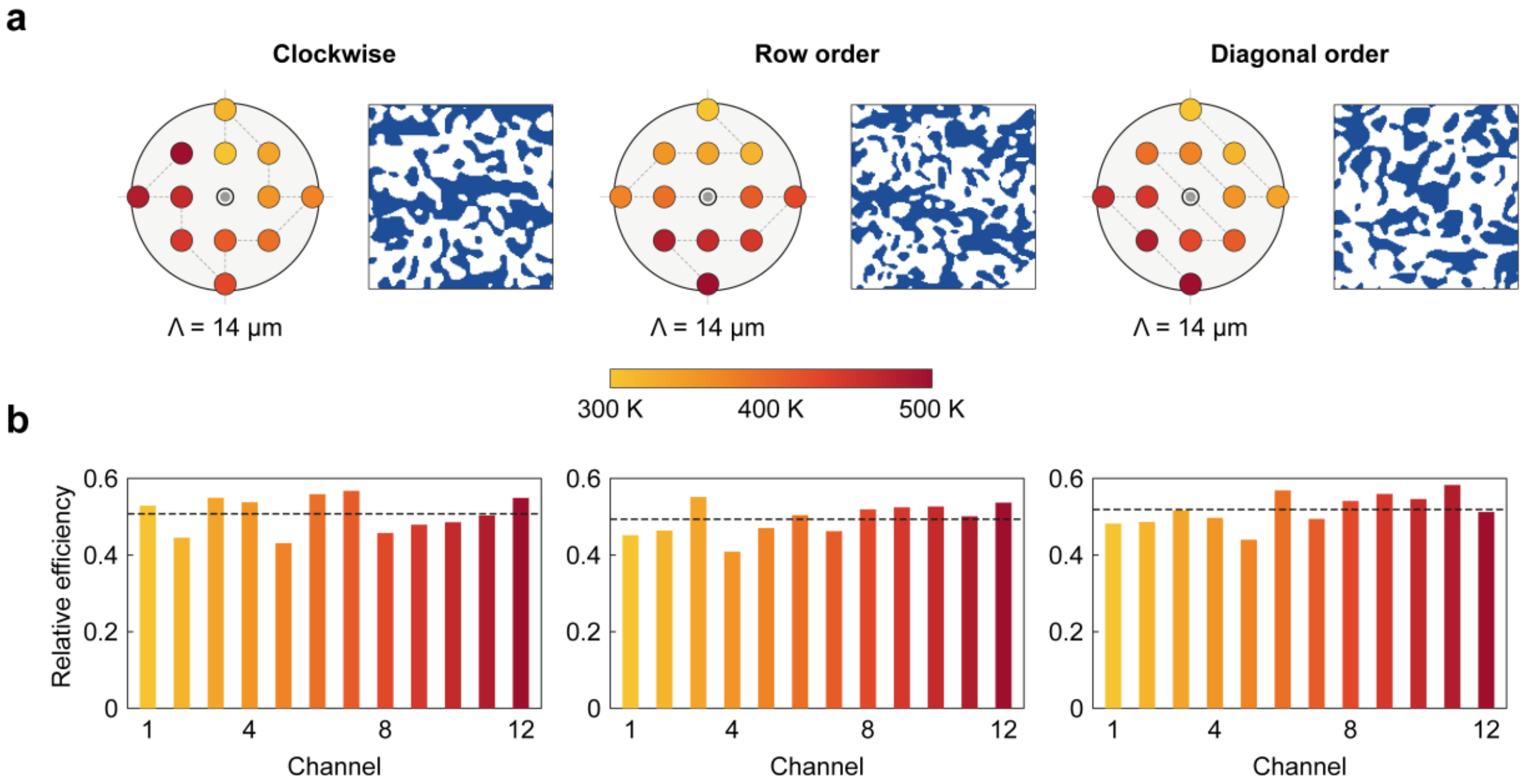

**Supplementary Fig. 2 | Assignment of target orders to temperatures. a**. The three assignments of target orders to temperatures for the 12-level device: the clockwise assignment of the main text, the row order and the diagonal order. Left, target orders in $k$-space, colored by temperature (300–500 K, color bar), with dashed lines connecting consecutive temperatures. Right, unit cell of the best freeform design for each assignment (period 14 µm, patterned Ge in navy). **b**. Relative efficiency $\eta_i$ at each temperature of the designs in **a**. Dashed lines, mean.

# Supplementary Note 3 | Design-space parameterization

The discrete-rectangle design space describes the unit cell as a $5 \times 5$ grid of square cells of side $d = \Lambda/5$, with centers $(x_k, y_l)$ (Supplementary Fig. 3a). Each cell holds one Ge rectangle with sides parallel to $x$ and $y$. Confining every rectangle to its own cell keeps the layout free of overlaps, so the mapping from the latent variables to the pattern stays continuous and differentiable throughout the optimization.

The rectangle in cell $(k, l)$ is described by four latent variables $a_1, a_2, a_3, a_4 \in [0, 1]$, which set the distances from the cell center to its left, right, bottom and top edges in units of $d/2$ (Supplementary Fig. 3b):

$$x^- = x_k - a_1 \frac{d}{2}, \; x^+ = x_k + a_2 \frac{d}{2}, \; y^- = y_l - a_3 \frac{d}{2}, \; y^+ = y_l + a_4 \frac{d}{2} \tag{S1}$$

The side lengths are therefore $(a_1 + a_2)d/2$ and $(a_3 + a_4)d/2$, and the rectangle center is shifted from the cell center by $(a_2 - a_1)d/4$ and $(a_4 - a_3)d/4$. The four values thus set both the size and the position of the rectangle. The 25 rectangles are described by 100 latent variables, which are initialized uniformly at random and clipped to $[0, 1]$ after every update.

Very narrow rectangles and gaps are difficult to fabricate. We therefore add a length-scale penalty (Supplementary Fig. 3c)

$$P_{\text{rect}} = \gamma_{\text{rect}} \left[ \sum (w_{\min} - w)_+^2 + \sum (g_{\min} - g)_+^2 \right] \tag{S2}$$

where $w$ and $g$ are the widths of the rectangles and the gaps between neighboring rectangles along $x$ and $y$ (including across the period boundary), normalized by $d/2$, and $(\cdot)_+ = \max(\cdot, 0)$. The sums run over widths with $0 < w < w_{\min}$ and gaps with $0 < g < g_{\min}$. We used $w_{\min} = g_{\min} = 0.5$, i.e. a minimum width and gap of $d/4 = 450$, 600 and 700 nm for $\Lambda = 9$, 12 and 14 µm, and $\gamma_{\text{rect}} = 2$.

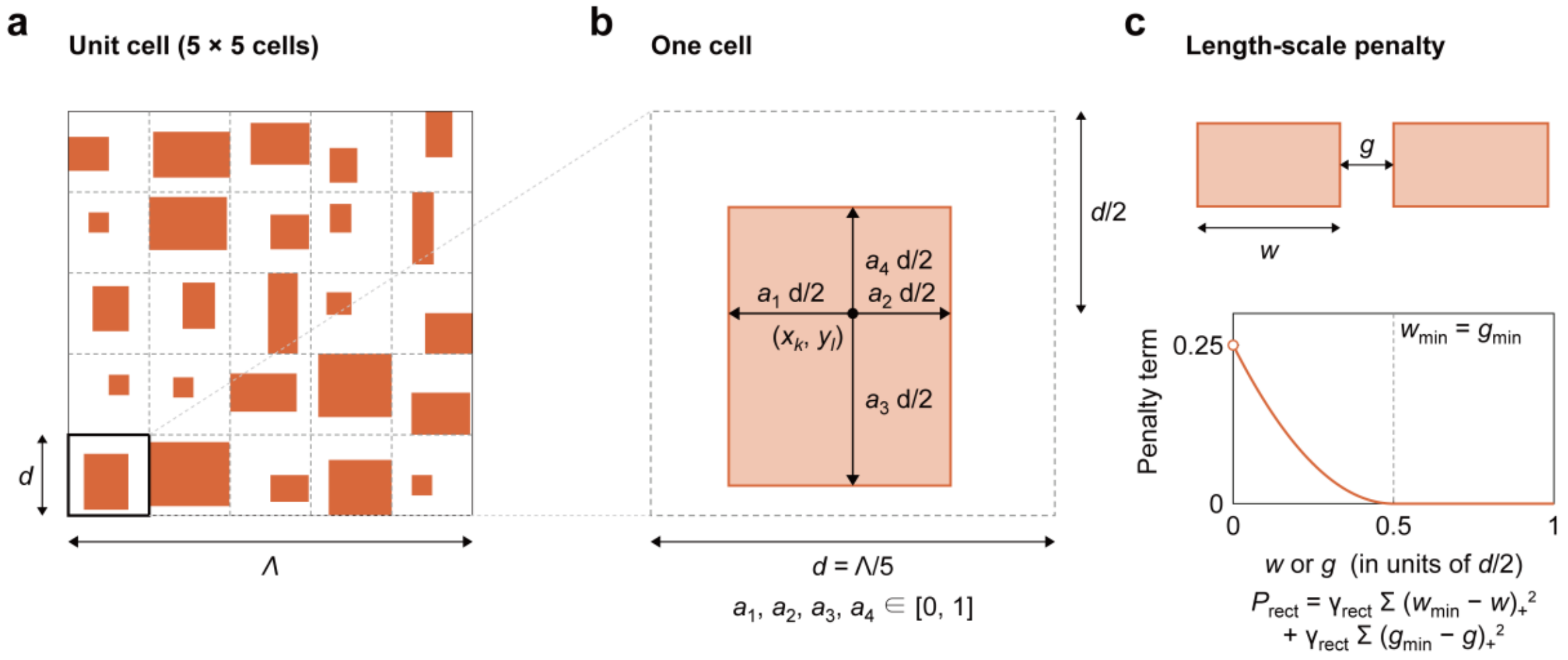

**Supplementary Fig. 3 | Discrete-rectangle parameterization. a**. Unit cell of period $\Lambda$ divided into $5 \times 5$ cells of side $d = \Lambda/5$, each holding one rectangle (the 4-level design is shown). **b**. One cell. The latent variables $a_1, \ldots, a_4 \in [0, 1]$ set the distances from the cell center $(x_k, y_l)$ to the four edges in units of $d/2$. **c**. Length-scale penalty on the rectangle width $w$ and the gap $g$ between neighboring rectangles, both in units of $d/2$.

In the freeform design space, the latent map $\theta_{\mathrm{ff}}$ has one value per 100 nm × 100 nm pixel ($N_{\mathrm{px}} = \Lambda/100$ nm = 90, 120 and 140 for $\Lambda$ = 9, 12 and 14 µm) and is initialized uniformly at random. The density $\rho$ is obtained as

$$\tilde{\rho} = \mathrm{norm}[G_\sigma * \mathrm{sig}(\theta_{\mathrm{ff}})], \quad \rho = \frac{1}{1+\exp\left[-\kappa\left(\tilde{\rho}-\frac{1}{2}\right)\right]} \tag{S3}$$

where sig is the logistic sigmoid, $G_\sigma$ is a 25 × 25-pixel Gaussian kernel of standard deviation $\sigma$ applied with periodic boundaries, and norm rescales the result to [0, 1]. $\sigma$ grows linearly from 0.01 to 3.0 pixels over the first 40% of the iterations (3.5 pixels for $N = 12$) and is then held fixed. $\kappa$ grows linearly from 5 to 400 over the whole run. The binarization penalty is

$$P_{\mathrm{ff}} = \gamma_{\mathrm{ff}} \langle \rho(1 - \rho) \rangle \tag{S4}$$

where $\langle \cdot \rangle$ is the mean over pixels. $\gamma_{\mathrm{ff}}$ is zero for the first 40% of the iterations and then grows linearly to 0.3. The final design is binarized at $\rho = 0.5$. The percentages refer to the planned number of iterations (800 or 1,000), and a run can stop earlier (Methods).

For the tolerance analysis (Fig. 6), the binary freeform pattern is offset by $\Delta$ along the boundary normal using a signed-distance field. For the robust freeform designs, the eroded and dilated variants ($\Delta = \mp 10$ nm) are generated during the optimization by shifting the projection threshold in proportion to the local gradient of the filtered density, so that the boundary moves by $\mp 10$ nm. Because a 10-nm shift is much smaller than a 100-nm pixel, these patterns are resampled on a finer grid.

# Supplementary Note 4 | Results at every temperature

Supplementary Fig. 4 gives the diffraction-efficiency maps of all designs in Figs. 3 and 4 at every temperature, together with the relative efficiency $\eta_i$ and the diffraction efficiency into the target order.

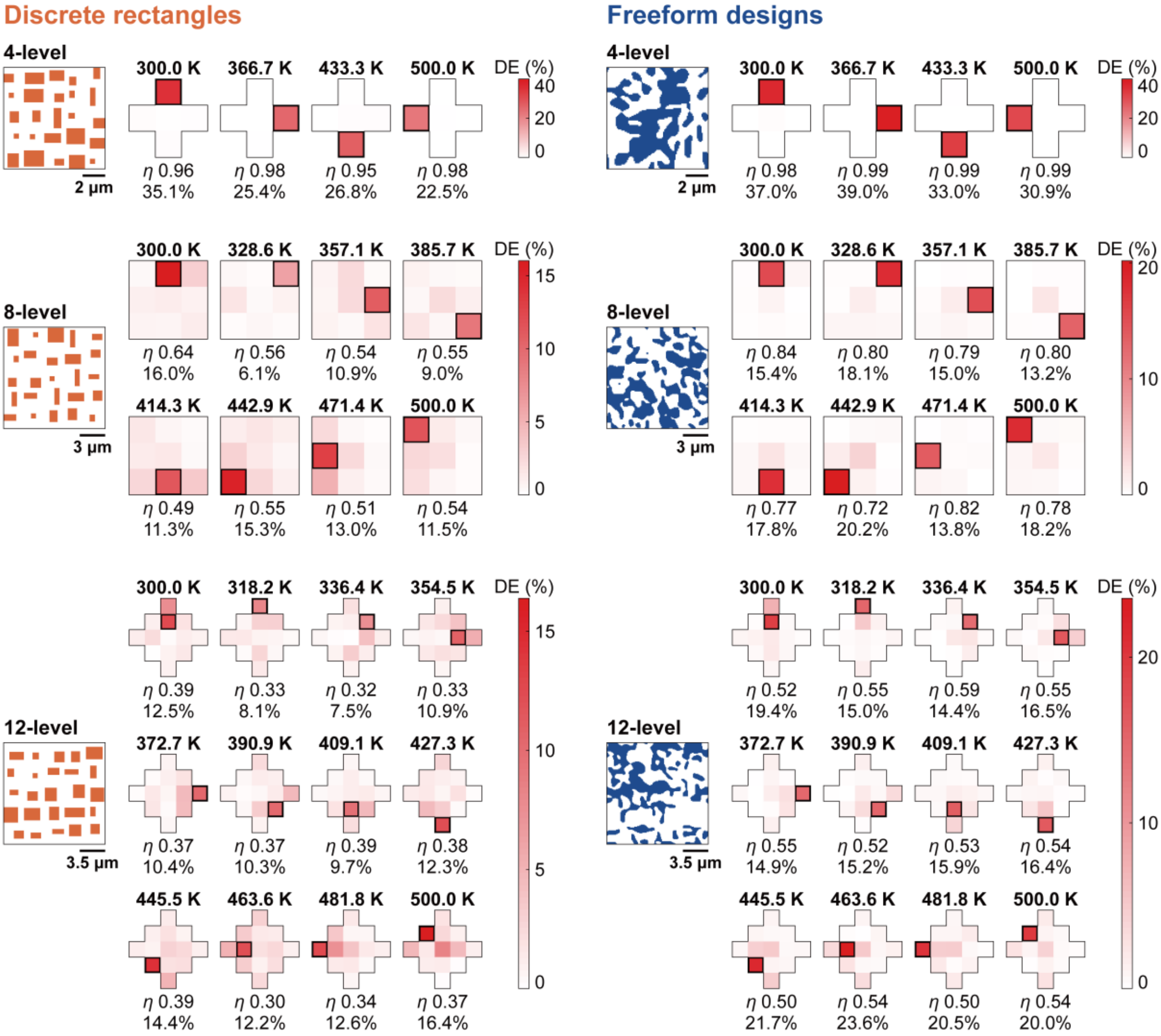

**Supplementary Fig. 4 | Diffraction-efficiency maps at every temperature.** Reflected diffraction efficiency (DE) of the propagating orders at all $N$ temperatures for the discrete-rectangle (left) and freeform (right) designs with $N = 4$, 8 and 12. The numbers below each map give $\eta_i$ (upper line) and the DE of the target order (lower line).

# Supplementary Note 5 | Response between the design temperatures

Supplementary Fig. 5 shows the diffraction efficiency into each target order and the total reflection as the temperature is swept from 300 to 500 K in steps of 2 K. Each target order reaches its maximum within 8 K of its design temperature. For $N = 8$ and 12, the peaks are 20–34 K wide (median full width at half maximum of the inner channels of each design), about as wide as the spacing between the design temperatures (28.6 and 18.2 K), so neighboring channels overlap, and the reflected power moves gradually from one target order to the next. Between the design temperatures, other target orders can also show secondary maxima. In two cases, such an order becomes brighter than the target order of the current channel: the order (1, 0) of the second channel of the 4-level freeform design from 466 to 484 K, and the target order of the second channel of the 12-level freeform design at 342 K. The total reflection also varies with temperature, between 0.10 and 0.67 across all designs. At the design temperatures, it is 0.11–0.45. The rest is absorbed in the 10-nm Ti adhesion layer and the Au back-reflector, and 85–88% of the absorbed power goes into the Au (Supplementary Table 1). The ratio hardly depends on the design or the temperature and is 0.12 (Ti to Au) for an unpatterned film, so it is set by the layer stack.

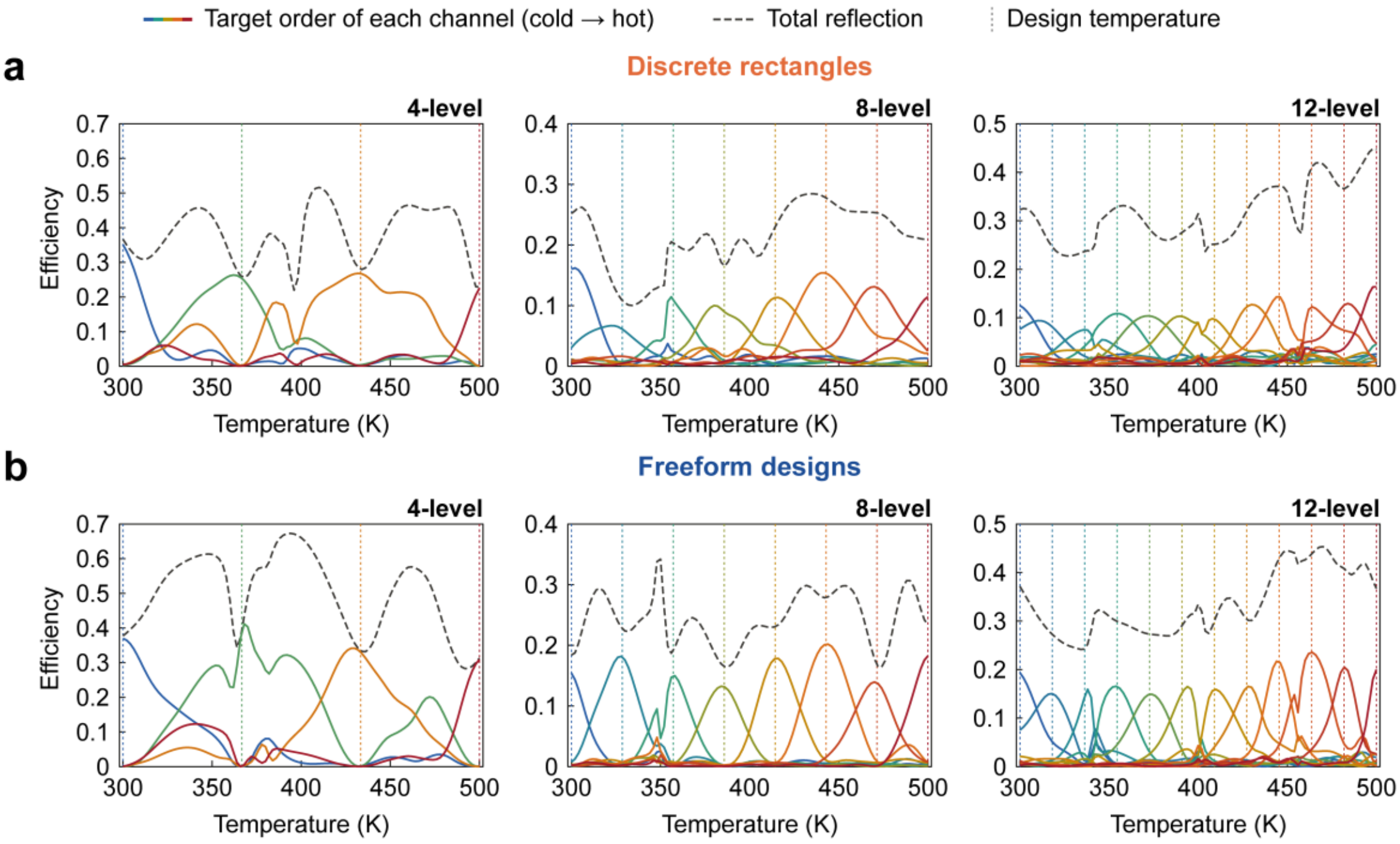

**Supplementary Fig. 5 | Response between the design temperatures.** Diffraction efficiency into the target order of each channel (colored from the coldest to the hottest channel) and total reflection (dashed) versus temperature for the discrete-rectangle (**a**) and freeform (**b**) designs with $N = 4$, 8 and 12. Dotted vertical lines mark the design temperatures.

**Supplementary Table 1 | Absorption in the metal layers.** Total reflection and absorption in the 10-nm Ti layer and in the Au back-reflector for the designs of Figs. 3 and 4 at the first, a middle and the last design temperature.

| $N$ | $T$ (K) | Total reflection | | Ti absorption | | Au absorption | |
|---|---|---|---|---|---|---|---|
| | | **Discrete rectangles** | **Freeform designs** | **Discrete rectangles** | **Freeform designs** | **Discrete rectangles** | **Freeform designs** |
| 4 | 300 | 0.37 | 0.38 | 0.08 | 0.08 | 0.55 | 0.55 |
| | 433 | 0.28 | 0.34 | 0.11 | 0.09 | 0.62 | 0.58 |
| | 500 | 0.23 | 0.31 | 0.09 | 0.09 | 0.68 | 0.60 |
| 8 | 300 | 0.25 | 0.18 | 0.10 | 0.10 | 0.65 | 0.71 |
| | 414 | 0.23 | 0.23 | 0.11 | 0.11 | 0.67 | 0.66 |
| | 500 | 0.21 | 0.23 | 0.12 | 0.10 | 0.67 | 0.66 |
| 12 | 300 | 0.33 | 0.37 | 0.10 | 0.09 | 0.58 | 0.54 |
| | 409 | 0.25 | 0.30 | 0.10 | 0.09 | 0.65 | 0.61 |
| | 500 | 0.45 | 0.37 | 0.07 | 0.08 | 0.48 | 0.56 |

# Supplementary Note 6 | Absolute-efficiency designs

The upper bound (Supplementary Note 9) and the quasinormal mode analysis (Supplementary Note 10) concern freeform designs optimized for the worst-channel diffraction efficiency itself rather than for the relative efficiency (absolute-efficiency designs). They use the same freeform parameterization as the main designs, with filter widths $\sigma = 2$, 3 and 3.5 pixels for $N = 4$, 8 and 12. Their worst-channel diffraction efficiency is 0.61, 0.29 and 0.18. Supplementary Fig. 6 shows their diffraction-efficiency maps at every temperature, together with discrete-rectangle designs optimized for the same objective (the better of two runs for each $N$). The worst-channel diffraction efficiency of the rectangle designs is 0.43, 0.19 and 0.07, lower than that of the freeform designs at every $N$. Compared with the freeform designs of the main text, the absolute-efficiency designs raise the mean diffraction efficiency into the target order from 0.35, 0.16 and 0.18 to 0.64, 0.32 and 0.22, while the mean relative efficiency drops from 0.99, 0.79 and 0.54 to 0.89, 0.52 and 0.36. They reflect 0.57–0.74 of the incident power at the design temperatures, compared with 0.11–0.45 for the designs of the main text (Supplementary Note 5).

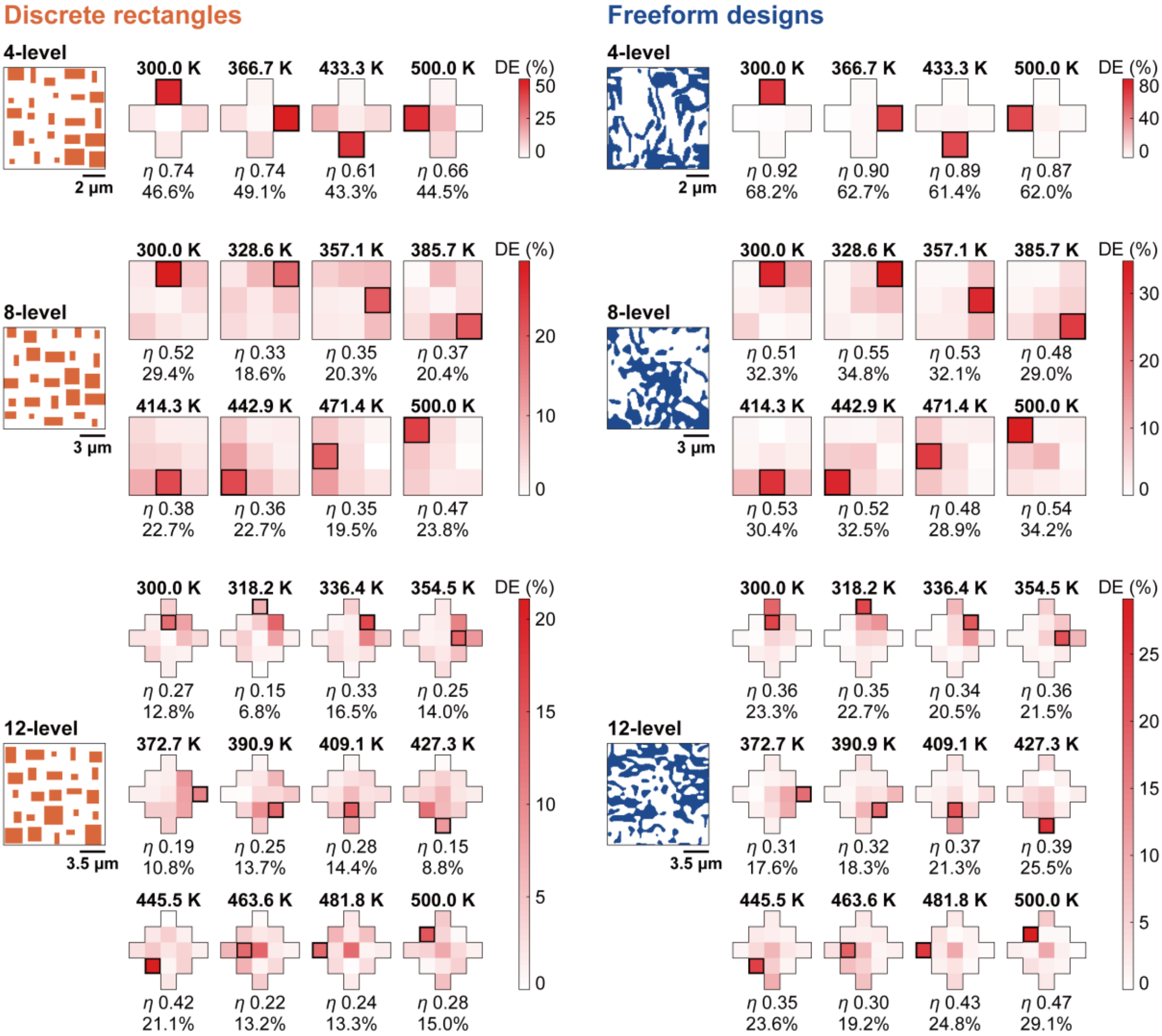

**Supplementary Fig. 6 | Absolute-efficiency designs.** Unit cells and reflected diffraction efficiency (DE) of the propagating orders at all $N$ temperatures for the discrete-rectangle (left) and freeform (right) designs optimized for the worst-channel diffraction efficiency, with $N = 4$, 8 and 12. The numbers below each map give $\eta_i$ (upper line) and the DE of the target order (lower line).

# Supplementary Note 7 | 16-level switching

For $N = 16$, the period is $\Lambda = 16$ μm, and 20 orders propagate besides the zeroth order. The 16 target orders are these propagating orders except the four first orders $(0, \pm 1)$ and $(\pm 1, 0)$. As for $N = 12$, the target order moves clockwise as the temperature increases. The freeform design reaches a mean relative efficiency of 0.31 and a mean diffraction efficiency into the target order of 0.15, compared with 0.18 and 0.07 for the rectangle design (Supplementary Fig. 7). For the freeform design, the target order is the brightest order at all 16 temperatures, whereas for the rectangle design it is the brightest at 11 of them.

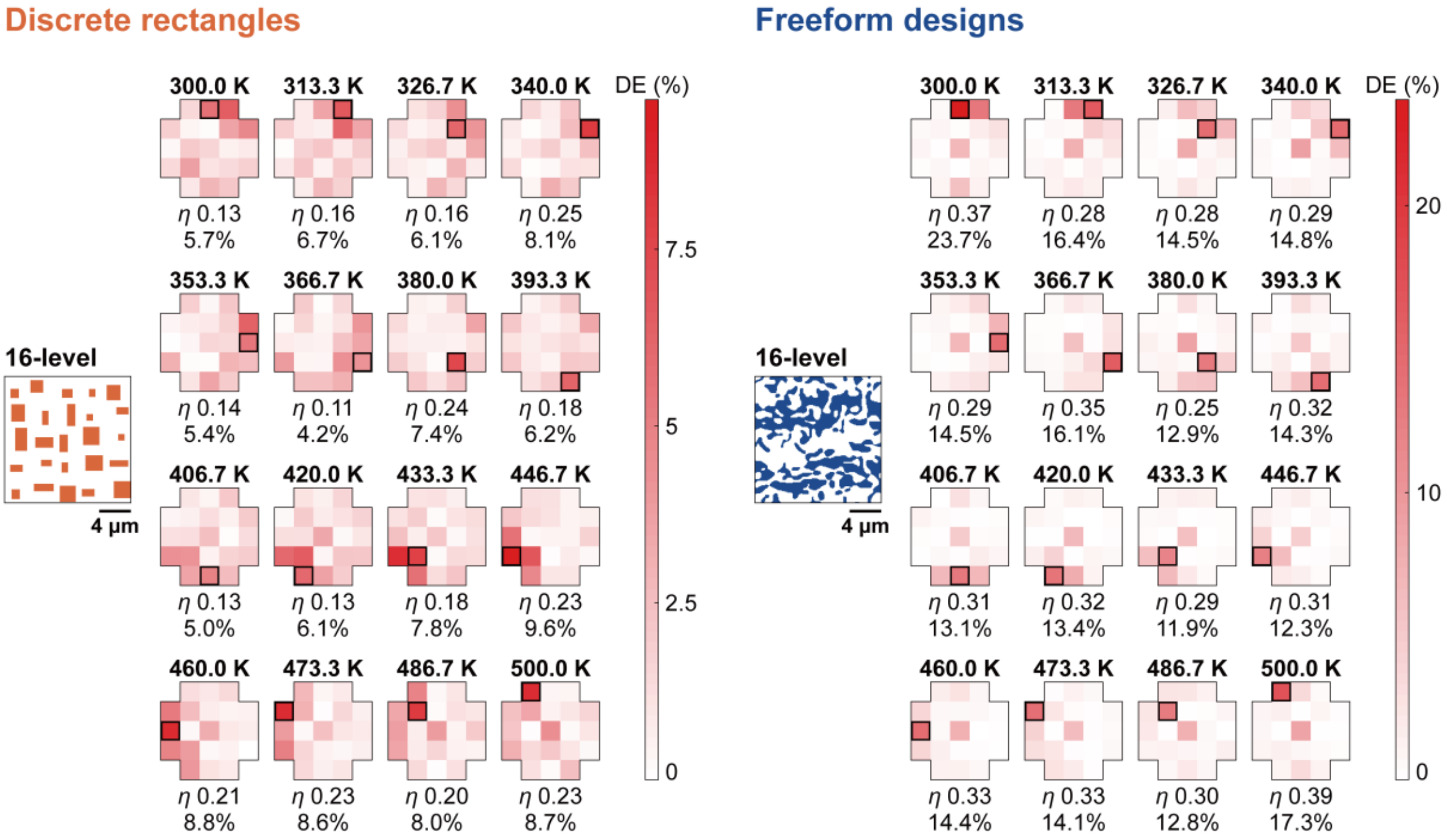

**Supplementary Fig. 7 | 16-level designs.** Unit cell and reflected diffraction efficiency (DE) of the propagating orders at all 16 temperatures for the discrete-rectangle (left) and freeform (right) designs (period 16 μm). The numbers below each map give $\eta_i$ (upper line) and the DE of the target order (lower line).

# Supplementary Note 8 | Comparison with finite-element simulations

To check the RCWA results independently, we simulated the 12-level designs with the finite-element method (FEM, COMSOL Multiphysics) at all 12 design temperatures (Supplementary Fig. 8). The diffraction-efficiency maps agree closely. The mean relative efficiency is 0.36 (RCWA) and 0.35 (FEM) for the rectangle design, and 0.54 and 0.48 for the freeform design. For the other designs, the FEM values are 0.95 (rectangles, $N = 4$), 0.53 (rectangles, $N = 8$), 0.17 (rectangles, $N = 16$), 0.92 (freeform, $N = 4$), 0.69 (freeform, $N = 8$) and 0.26 (freeform, $N = 16$), against 0.97, 0.55, 0.18, 0.99, 0.79 and 0.31 with RCWA. In the FEM results, the target order is the brightest reflected order at every design temperature for all six designs of Figs. 3 and 4 and for the 16-level freeform design.

Because the relative efficiency does not include the total reflection, we also compared the diffraction efficiency into the target order of the four freeform designs. The worst-channel diffraction efficiency is 0.31 (FEM) and 0.31 (RCWA) for $N = 4$, 0.11 and 0.13 for $N = 8$, 0.11 and 0.14 for $N = 12$, and 0.10 and 0.12 for $N = 16$. The mean over the design temperatures is 0.35 and 0.35, 0.15 and 0.16, 0.16 and 0.18, and 0.13 and 0.15.

We also simulated the three absolute-efficiency freeform designs of Supplementary Note 6 with FEM. Their total reflection agrees with RCWA (0.54–0.74 against 0.57–0.74), and the mean relative efficiency is 0.88 (FEM) and 0.89 (RCWA) for $N = 4$, 0.47 and 0.52 for $N = 8$, and 0.31 and 0.36 for $N = 12$. The worst-channel diffraction efficiency, which is compared with the upper bound in Fig. 5a, is 0.60, 0.23 and 0.12 (FEM) against 0.61, 0.29 and 0.18 (RCWA).

The finite-element model consists of a single unit cell with Floquet periodic boundary conditions along $x$ and $y$, illuminated at normal incidence by $x$-polarized light at $\lambda = 6.5$ µm. Every propagating reflected order is represented by a diffraction-order port for each of the two polarizations, and the diffraction efficiencies are obtained from the $S$-parameters. Ge is lossless with the same temperature-dependent refractive index as in the RCWA calculations, and Ti and Au are described by the same optical constants as in the RCWA calculations (Methods). For the 4-level design at 300 K, the total reflection and the absorption add up to unity to within $10^{-9}$, refining the mesh from 0.23 to 1.24 million elements changes the target-order efficiency by 0.006, and a taller air domain gives the same result. For an unpatterned film, the FEM reflectance agrees with a transfer-matrix calculation to within $1.2 \times 10^{-4}$.

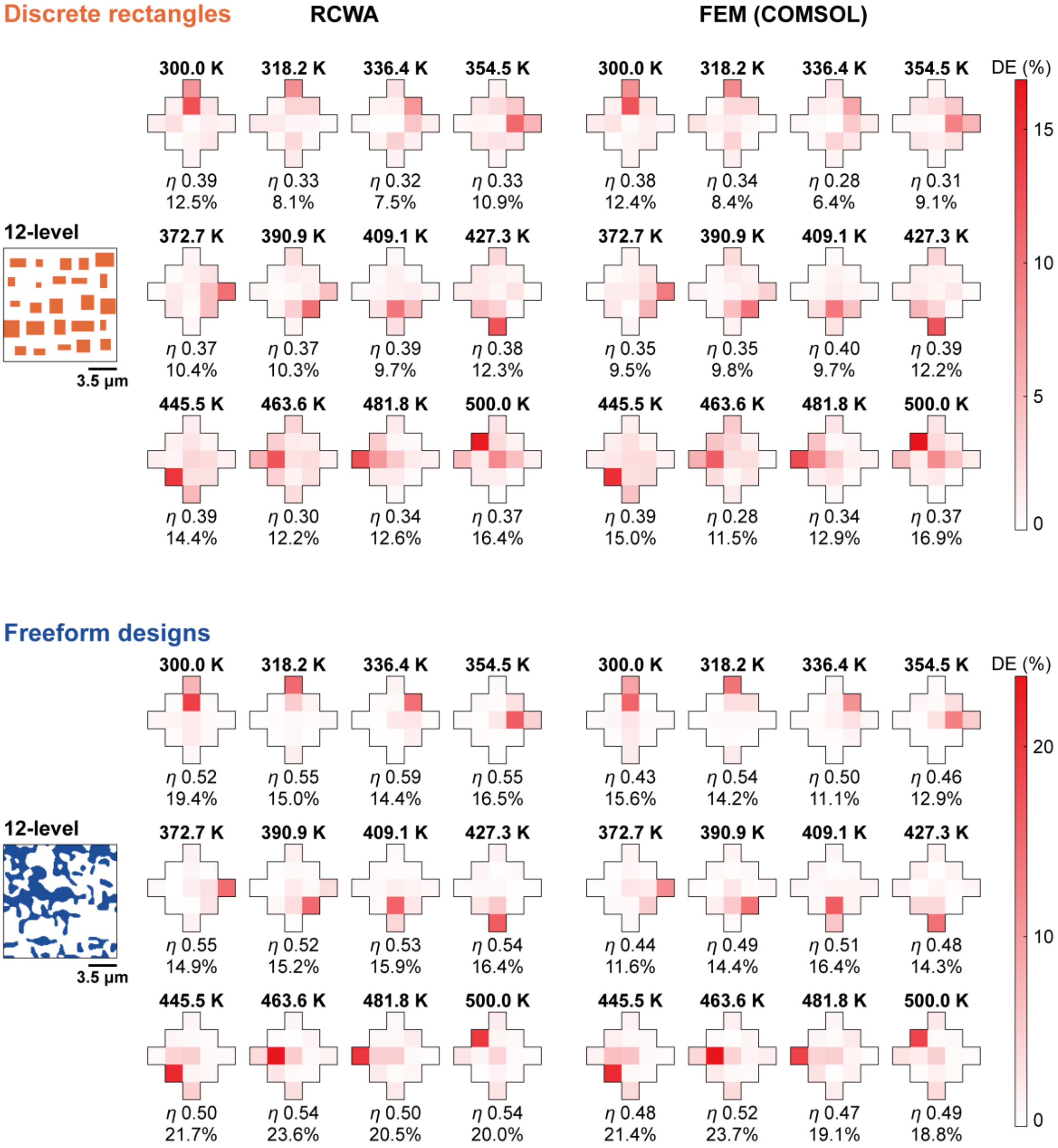

**Supplementary Fig. 8 | Comparison of RCWA and finite-element simulations.** Reflected diffraction efficiency (DE) of the 12-level discrete-rectangle (top) and freeform (bottom) designs at all 12 temperatures, computed with RCWA (left) and with the finite-element method (COMSOL, right). The numbers below each map give $\eta_i$ (upper line) and the DE of the target order (lower line). One color scale is used for each design.

# Supplementary Note 9 | Upper bound on the diffraction efficiency

We computed an upper bound on the worst-channel diffraction efficiency that any binary pattern in the design region can reach. As described in the main text, the scattering problem at all $N$ temperatures is written as a quadratically constrained quadratic program (QCQP) in a basis of 100-nm pixels, with constraints that require the same pattern at every temperature, and is relaxed to a semidefinite program (SDP). The dual of the relaxation gives a certified upper bound. The layers below the pattern are part of the background problem, and the unknowns are the polarization in each pixel of the 500-nm patterned layer (one cell along $z$). For every pixel and every pair of temperatures, the product of the polarization at one temperature and the field residual at the other is constrained to zero, so that each pixel is either air or Ge at all $N$ temperatures. The calculation assumes lossless Ge, lossy Ti and Au and $x$-polarized light at $\lambda = 6.5$ µm.

We compare the bound with the absolute-efficiency designs of Supplementary Note 6. At the operating channel spacings (66.7, 28.6 and 18.2 K), the bound is 0.83, 0.75 and 0.77, and the designs reach a worst-channel diffraction efficiency of 0.61, 0.29 and 0.18, i.e. 74, 39 and 23% of the bound (Fig. 5a and Supplementary Fig. 9b). The bound increases with the channel spacing. For a channel spacing $\Delta T$, the temperatures are $T_i = 300\text{ K} + (i - 1)\Delta T$, and only spacings with $T_N \leq 500$ K are computed. For $N = 8$ it is not monotonic, which repeated calculations confirmed. The three problems also differ in period (9, 12 and 14 µm) and in their target orders, so the effect of $N$ cannot be separated from that of the period. The bound increases as the pixel grid is refined and changes by less than 4% between 200- and 100-nm pixels (Supplementary Fig. 9a). The bound is certified but need not be tight. The true optimum lies between the designs and the bound, and the gap between the two grows with $N$.

The bound is obtained from a relaxation. In the QCQP, the field variables $x$ enter the objective and the constraints only through the matrix $X = xx^\dagger$. The SDP replaces this matrix by any positive-semidefinite matrix that satisfies the same constraints, which removes the condition that $X$ has rank one. Such a matrix can always be written as an expectation $E[xx^\dagger]$ over a set of fields with statistical weights, and each constraint of the QCQP then only needs to hold in expectation over these fields, not for each of them. For multi-level switching, the QCQP includes constraints for every pair of different temperatures, which require the fields at the two temperatures to come from the same pattern. Before the relaxation, the fields at all temperatures form a single solution, so these constraints together ensure a common pattern for all $N$ temperatures. After the relaxation, each of these constraints holds only in expectation, and together they no longer guarantee a common pattern. Adding temperatures adds more constraints of the same kind, which also hold only in expectation. As a result, the bound changes little with $N$ (0.83, 0.75 and 0.77), whereas the worst-channel diffraction efficiency of the designs drops from 0.61 to 0.18.

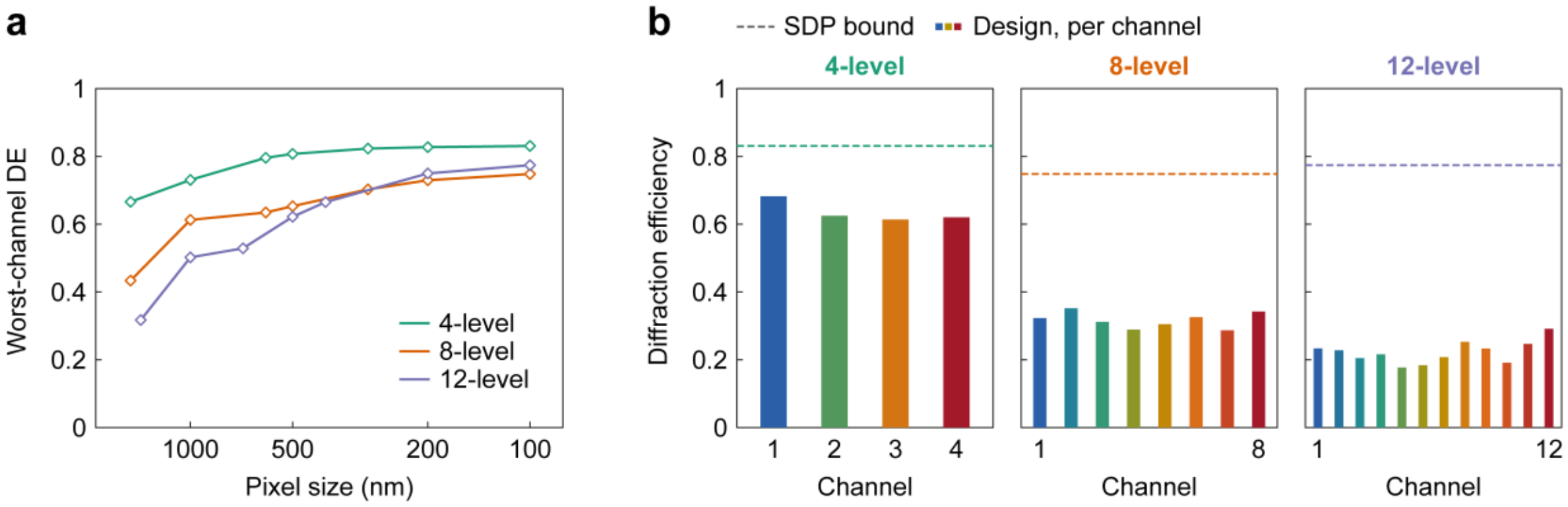

**Supplementary Fig. 9 | Upper bound on the worst-channel diffraction efficiency. a**. Certified upper bound on the worst-channel diffraction efficiency at the operating channel spacing versus the pixel size of the design grid for $N = 4$, 8 and 12. **b**. Diffraction efficiency into the target order of each channel of the absolute-efficiency designs, colored from the coldest to the hottest channel, and the bound at the operating spacing (dashed). The pixel size is 100 nm in **b**.

# Supplementary Note 10 | Quasinormal mode analysis

We analyzed the absolute-efficiency designs of Supplementary Note 6. At each design temperature, the reflection coefficient of every propagating order was computed at complex frequencies $z = \omega/\omega_0$ with $\omega_0 = 2\pi c/(6.5\ \mu\mathrm{m})$ (RCWA), and its poles were obtained from a rational fit. The Ge index was kept at its real value at each temperature, and Ti and Au were described by Drude models that match their refractive indices at 6.5 µm. Within the fitted frequency range, 35–51, 47–57 and 36–61 stable poles are found at each temperature for $N = 4$, 8 and 12. The poles were followed across the design temperatures, and the resulting modes were ranked by their contribution to the reflection coefficients. The five modes with the largest contribution, numbered $\mathrm{M}_1$–$\mathrm{M}_5$ in this order, have quality factors of 25–134, 55–83 and 23–98. For $N = 4$, twelve modes are followed across the design temperatures. The largest contribution of each to the reflection coefficients is 0.22–1.50 in amplitude, four of them exceed 0.85, and the same modes appear in all four channels. The reflection coefficient $S$ of each order, normalized to the incident field, is written as the sum of the contribution $M$ of these five modes and a background $B$ that contains everything else. $B$ is large and is not decomposed further. At each temperature, it contains 21–46 poles with quality factors above 170, none of which is among the five dominant modes.

In the off-target orders, $M$ and $B$ have similar magnitudes and nearly opposite phases, so they largely cancel (Supplementary Fig. 10). Using a phase difference of 0.75–1.25$\pi$ and a magnitude ratio of 0.5–2 as the criterion, this holds for 14 of 16 off-target cases for $N = 4$, 50 of 64 for $N = 8$ and 115 of 144 for $N = 12$. In the target orders, the two contributions cancel less. The 12-level design shows the same picture (Supplementary Fig. 11). This analysis describes how the designs suppress the off-target orders. It does not show that this cancellation limits the diffraction efficiency.

Supplementary Table 2 lists the five dominant modes of each design. Between 300 and 500 K, their resonance frequencies decrease by 2.06–2.38%, close to the relative index change $\Delta n/n = 2.31\%$. A mode whose energy lies entirely in the Ge would shift in frequency by $\Delta n/(n + \Delta n) = 2.26\%$, because the frequency scales as $1/n$, so the dominant modes are mostly confined to the Ge.

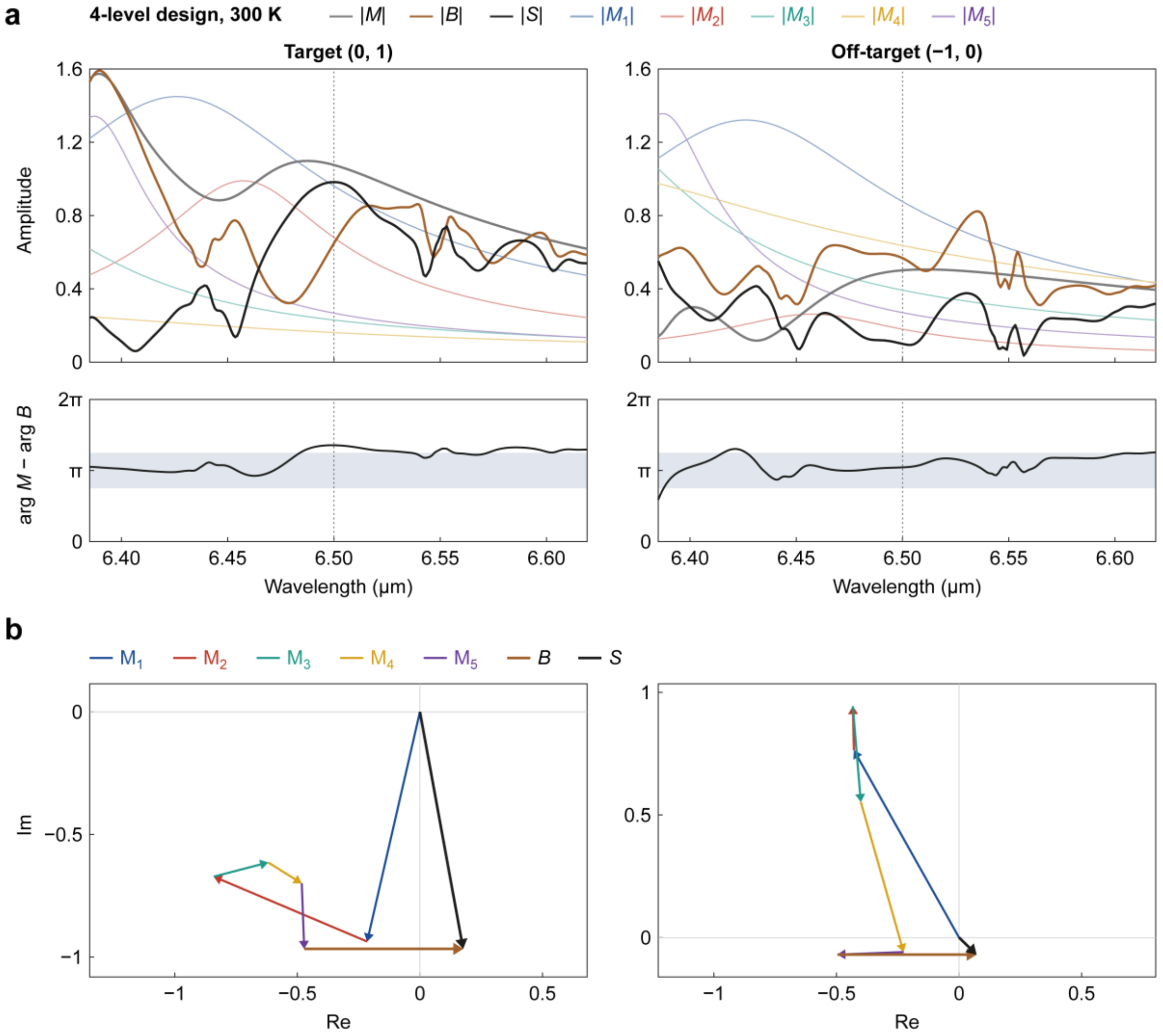

**Supplementary Fig. 10 | Mode and background contributions.** 4-level absolute-efficiency design at 300 K, target order (0, 1) and off-target order (−1, 0). **a**. Top, magnitudes of the reflection coefficient $S$, of the contribution $M = \mathrm{M}_1 + \ldots + \mathrm{M}_5$ of the five dominant modes, of the background $B = S - M$ and of the individual modes $\mathrm{M}_1$–$\mathrm{M}_5$ (thin lines) versus wavelength. Bottom, phase difference $\arg M - \arg B$. Shaded band, $0.75\pi$–$1.25\pi$. Dotted line, $\lambda = 6.5$ μm. **b**. Phasors at $\lambda = 6.5$ μm ($z = 1$). $\mathrm{M}_1$ to $\mathrm{M}_5$ are added head to tail from the origin, and $B$ is added last, which ends at $S$ (arrow from the origin). The phase reference is chosen so that $B$ lies along the real axis, and Re and Im have the same scale. Each order is shown for the polarization component that carries its diffraction efficiency, defined with respect to its own plane of diffraction: s for the orders along $y$ ((0, ±1) and (0, ±2)) and p for the others.

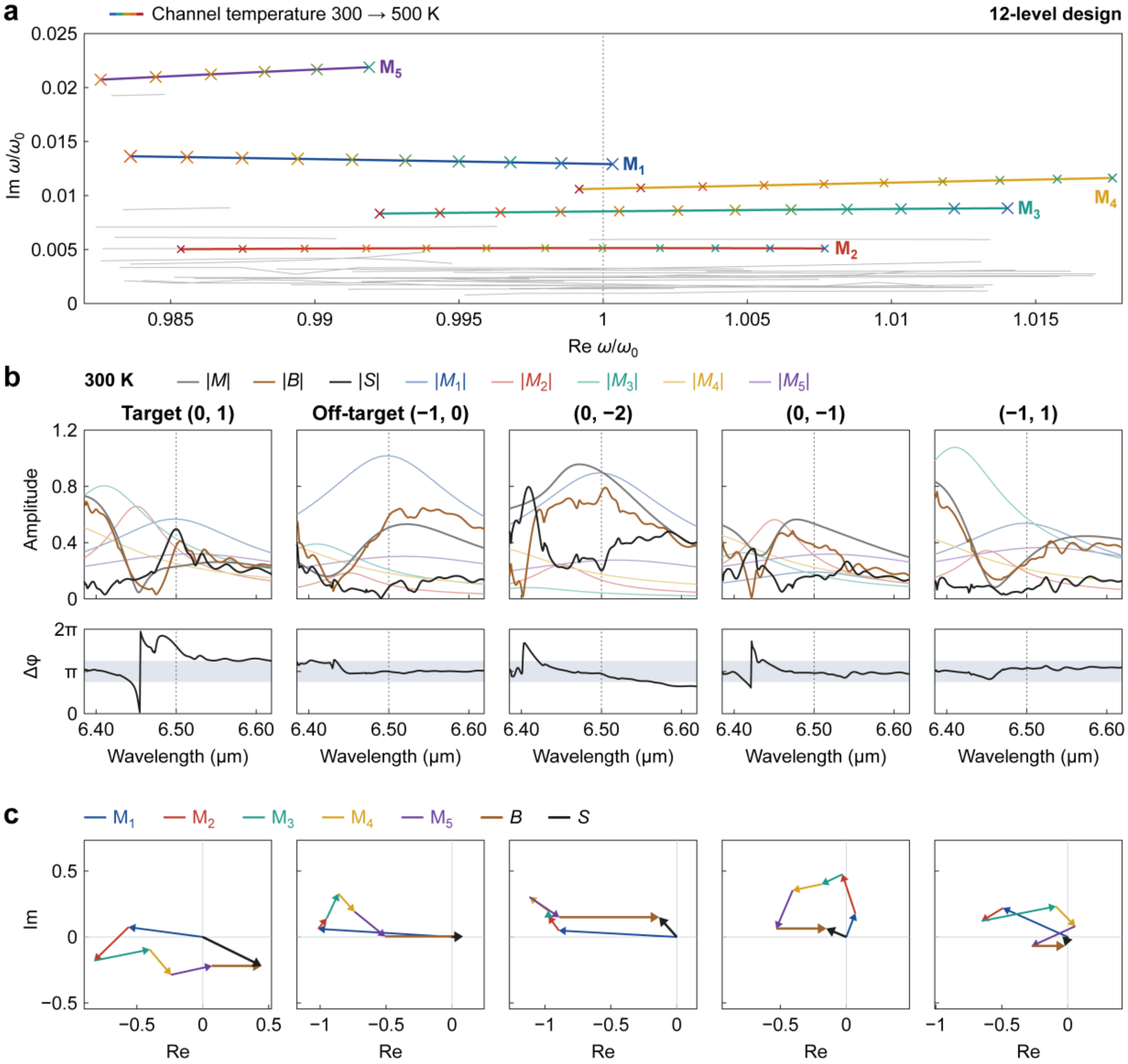

**Supplementary Fig. 11 | Quasinormal modes of the 12-level design. a**. Poles of the 12-level absolute-efficiency design in the complex plane $z = \omega/\omega_0$. $M_1$–$M_5$ are the five dominant modes, numbered by their contribution at $\lambda = 6.5$ μm as in Fig. 5b. Symbol color gives the channel temperature (300 to 500 K), and symbol size scales with the magnitude of the residue. Gray lines, other tracked modes. Dotted line, Re $z = 1$. **b**. $|M|$, $|B|$, $|S|$, $|M_1|$–$|M_5|$ and $\Delta\varphi = \arg M - \arg B$ at 300 K for the target order (0, 1) and the off-target orders (−1, 0), (0, −2), (0, −1) and (−1, 1), as in Supplementary Fig. 10a. All amplitude axes have the same range. **c**. Phasors at $\lambda = 6.5$ μm for the same orders, drawn as in Supplementary Fig. 10b with the same scale in all panels. Polarization components as in Supplementary Fig. 10.

**Supplementary Table 2 | Dominant modes of the absolute-efficiency designs.** Quality factor $Q$ and change of the resonance frequency Re $\omega$ between 300 and 500 K (scaled to 200 K for modes followed over part of the range). Modes $M_1$–$M_5$ are numbered by their contribution to the reflection coefficients at $\lambda = 6.5$ µm, as in Fig. 5b and Supplementary Fig. 11.

| **Mode** | **$N = 4$** | | **$N = 8$** | | **$N = 12$** | |
|---|---|---|---|---|---|---|
| | **$Q$** | **$\Delta$(Re $\omega$) (%)** | **$Q$** | **$\Delta$(Re $\omega$) (%)** | **$Q$** | **$\Delta$(Re $\omega$) (%)** |
| $M_1$ | 52 | −2.21 | 79 | −2.22 | 37 | −2.06 |
| $M_2$ | 76 | −2.19 | 83 | −2.25 | 98 | −2.24 |
| $M_3$ | 70 | −2.11 | 76 | −2.35 | 58 | −2.17 |
| $M_4$ | 25 | −2.38 | 55 | −2.07 | 45 | −2.25 |
| $M_5$ | 134 | −2.17 | 65 | −2.22 | 23 | −2.08 |

# Supplementary Note 11 | Rigid spectral shift of the designs of Figs. 3 and 4

The quasinormal mode analysis of Supplementary Note 10 shows that heating moves the dominant modes of the absolute-efficiency designs together. To check that the designs of Figs. 3 and 4 behave in the same way, the diffraction-efficiency spectra of all propagating orders were computed at every design temperature from 6.39 to 6.62 μm. As the temperature increases, the spectra move to longer wavelengths while keeping their shape (Supplementary Figs. 12 and 13). For each pair of neighboring channels, the frequency shift that best matches the two spectra is 2.2–2.3% per 200 K, or 0.71–0.74 nm/K, close to the 2.23–2.26% of the absolute-efficiency designs. With a single shift of 0.73 nm/K for all designs, the spectra of the (0, 1) order at all design temperatures fall onto one curve (Supplementary Fig. 14).

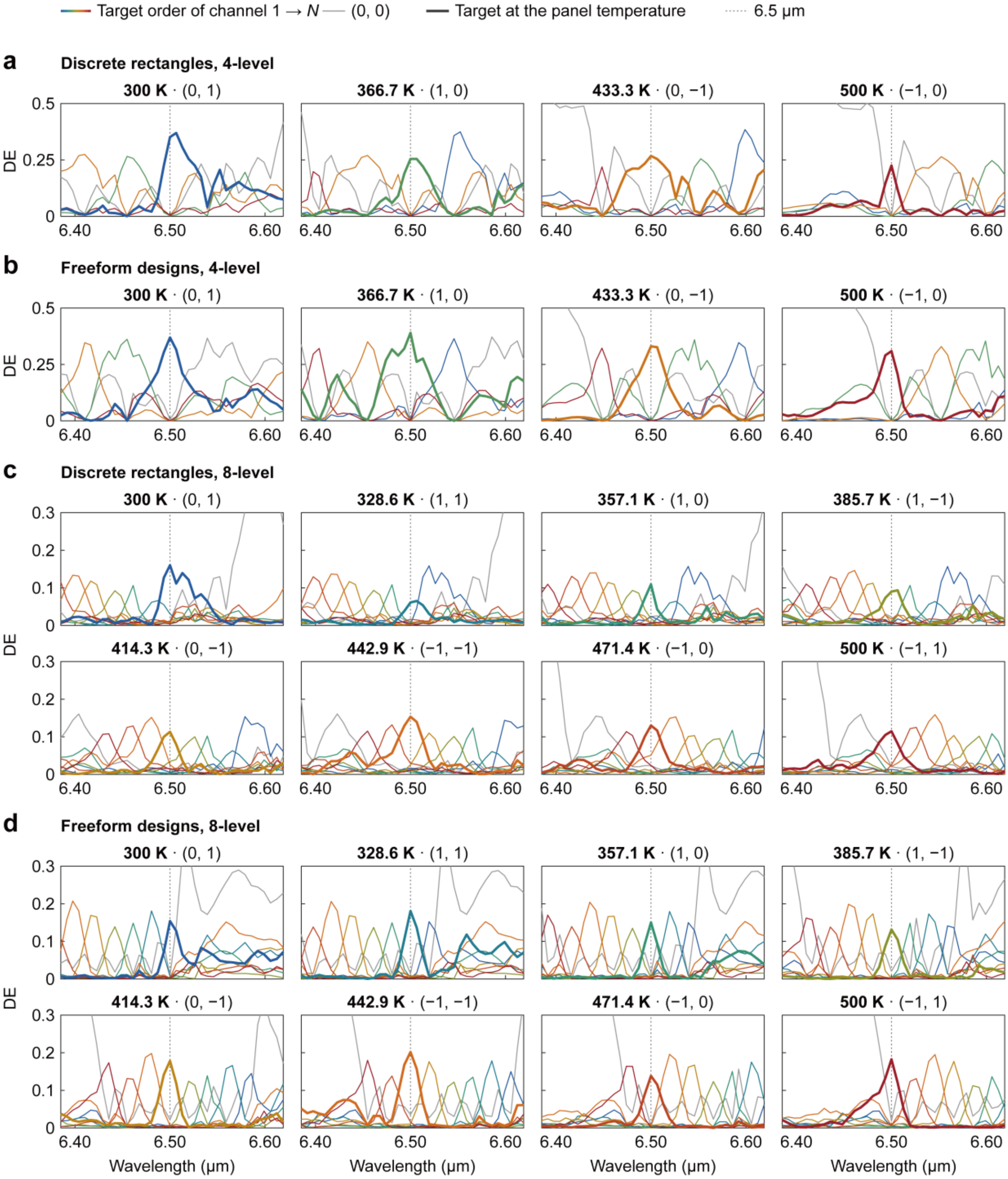

**Supplementary Fig. 12 | Diffraction-efficiency spectra of the 4- and 8-level designs at all design temperatures.** **a–d**. Diffraction efficiency of all propagating orders versus wavelength for the discrete-rectangle (**a**, **c**) and freeform (**b**, **d**) designs with $N = 4$ (**a**, **b**) and 8 (**c**, **d**). Each panel is one design temperature, labeled with the temperature and its target order. Each order is drawn in the color of the channel that targets it, from the coldest (blue) to the hottest (red) channel, and (0, 0) in gray. Thick line, target order at the panel temperature.

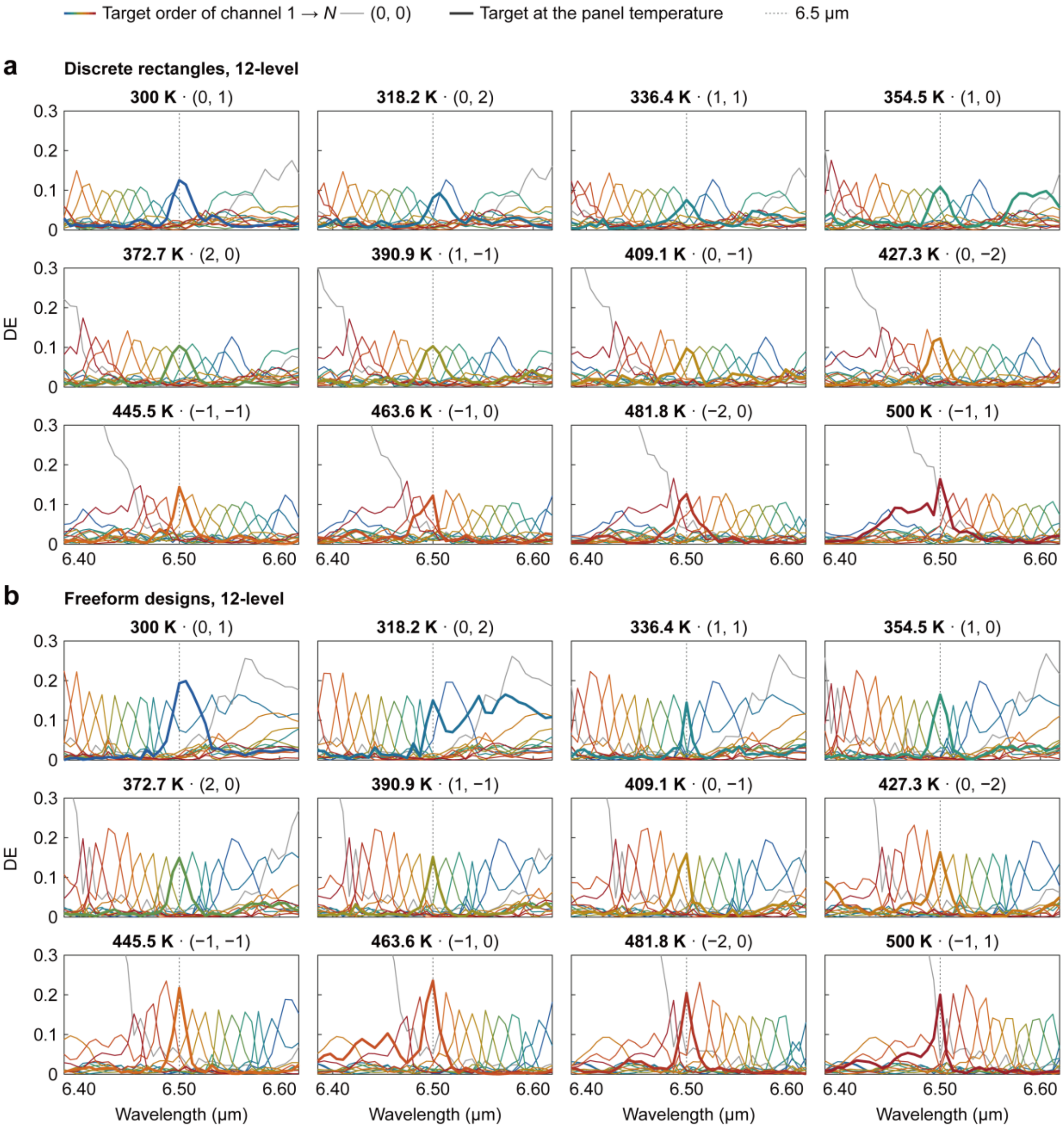

**Supplementary Fig. 13 | Diffraction-efficiency spectra of the 12-level designs at all design temperatures. a**,**b**. As in Supplementary Fig. 12 for the discrete-rectangle (**a**) and freeform (**b**) designs with $N = 12$.

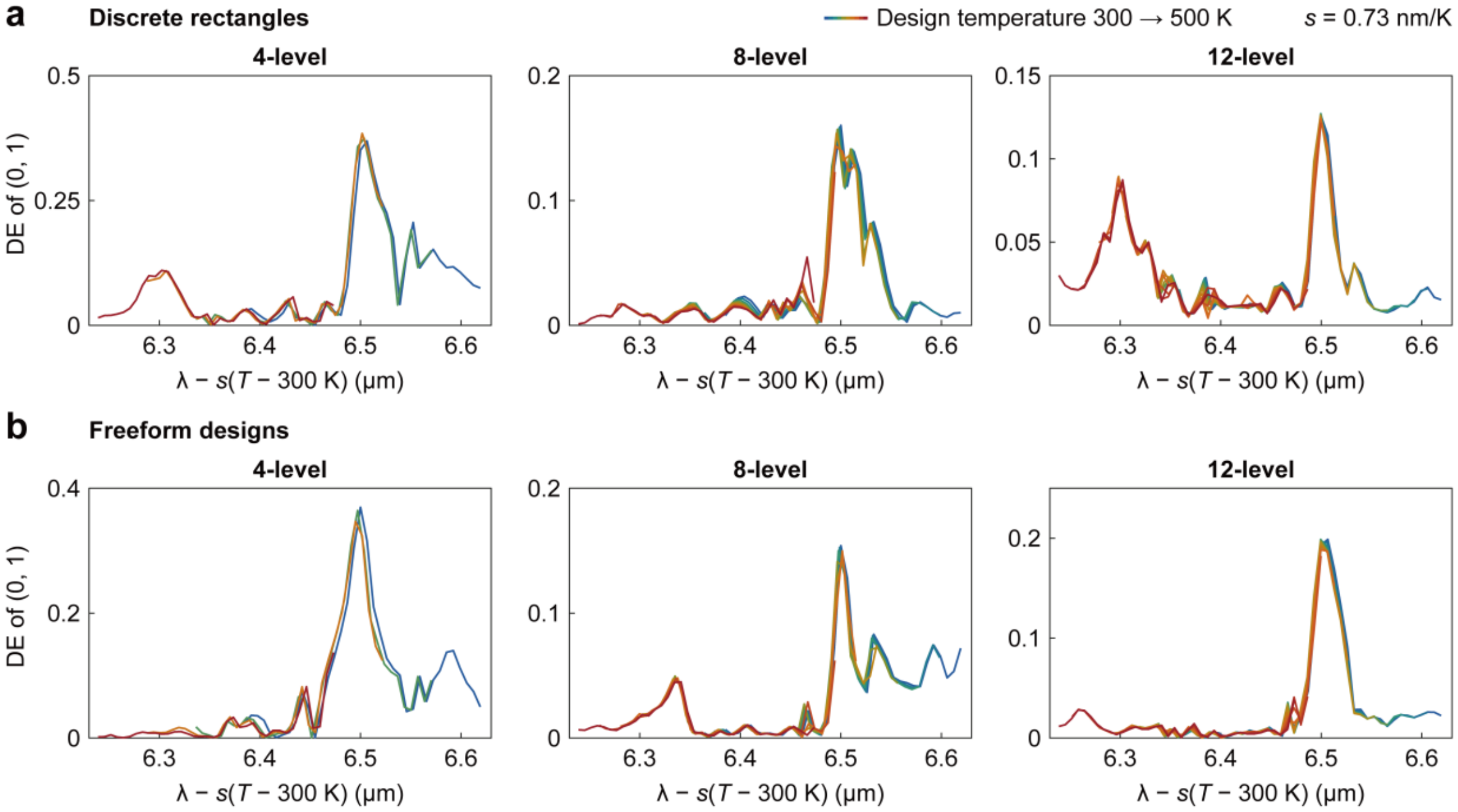

**Supplementary Fig. 14 | Spectra shifted by the temperature change.** Diffraction efficiency into the (0, 1) order, the target order at 300 K, at all design temperatures versus $\lambda - s(T - 300\ \mathrm{K})$ with $s = 0.73$ nm/K for all designs, for the discrete-rectangle (**a**) and freeform (**b**) designs with $N = 4$, 8 and 12. Color, design temperature from 300 K (blue) to 500 K (red). The y range differs between panels.

# Supplementary Note 12 | Sensitivity to wavelength, angle of incidence and polarization

Supplementary Fig. 15 shows the mean relative efficiency of the designs in Figs. 3 and 4 as the wavelength and the angle of incidence are varied. The full width at half maximum of the mean relative efficiency is 14–24 nm in wavelength. In angle, it is 1.3–3.1° for tilts in both the $x$–$z$ and $y$–$z$ planes. The designs are optimized for $x$-polarized light. When the polarization is rotated by 45°, the mean relative efficiency drops to 0.17–0.49 (35–49% of its value for $x$-polarized light), and for $y$-polarized light to 0.05–0.14.

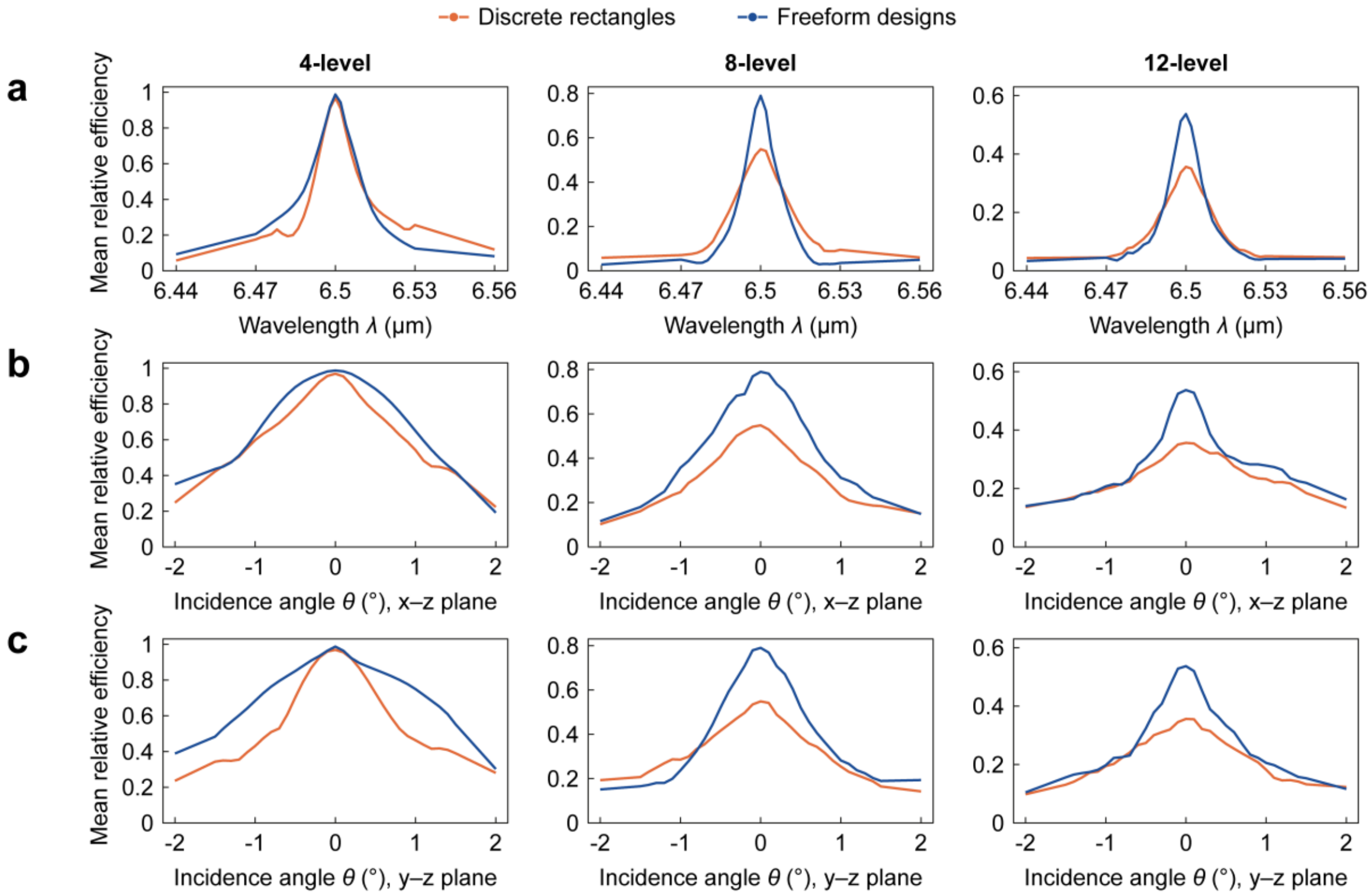

**Supplementary Fig. 15 | Sensitivity to wavelength and angle of incidence.** Mean relative efficiency of the discrete-rectangle (orange) and freeform (navy) designs with $N = 4$, 8 and 12 versus wavelength (**a**) and angle of incidence in the $x$–$z$ plane (**b**) and the $y$–$z$ plane (**c**). The temperatures are fixed at the design temperatures, and the light is $x$-polarized; **b** and **c** are at $\lambda = 6.5$ μm.

# Supplementary Note 13 | Fourier-order convergence

Supplementary Fig. 16 shows the mean relative efficiency of the designs in Figs. 3 and 4 as a function of the Fourier truncation, orders $[N_F, N_F]$ with $N_F$ = 7, 10, 15, 20, 25, 30, 35 and 40. All designs change little beyond $N_F = 20$. From $N_F = 25$, used for all reported values, to $N_F = 40$, the mean relative efficiency changes by less than 2% for all designs except the 8-level freeform design, which decreases from 0.79 to 0.76 (−3%).

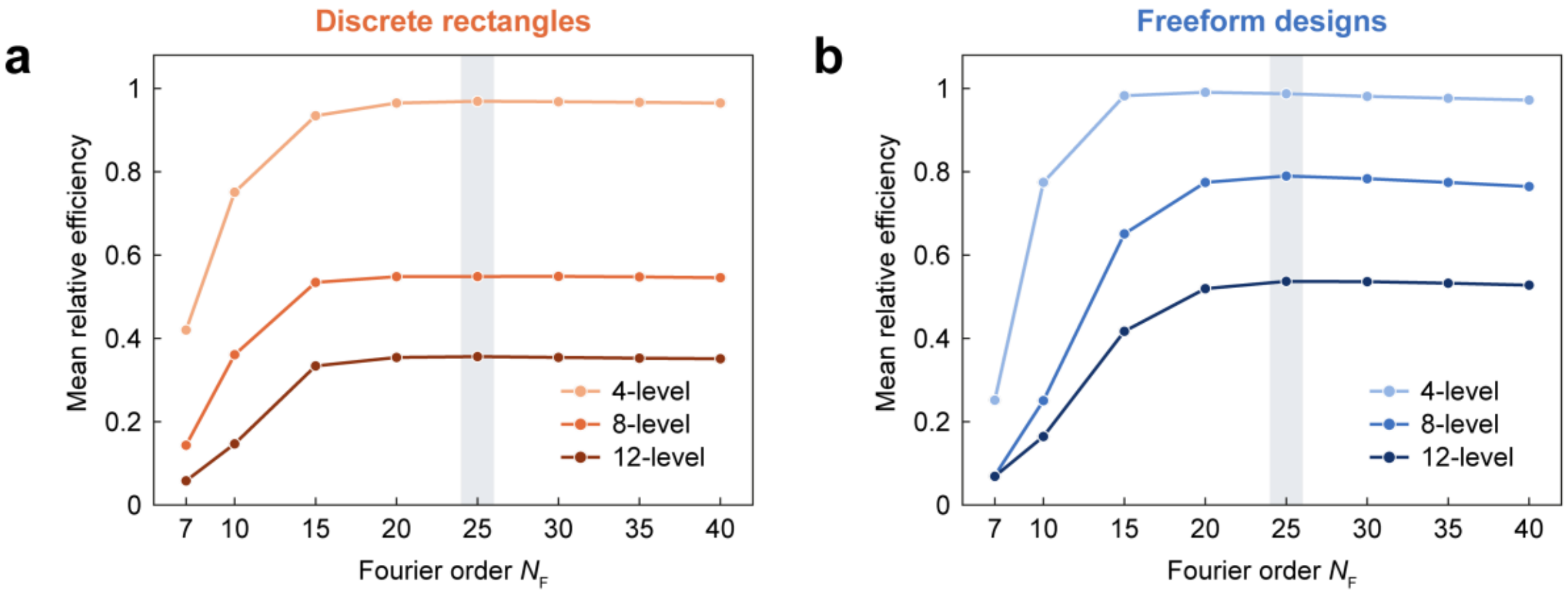

**Supplementary Fig. 16 | Convergence with the number of Fourier orders.** Mean relative efficiency of the discrete-rectangle (**a**) and freeform (**b**) designs with $N$ = 4, 8 and 12 versus the Fourier order $N_F$, i.e. orders $[N_F, N_F]$ and $(2N_F + 1)^2$ harmonics. The gray band marks $N_F = 25$, used for all reported values.